\documentclass[11pt]{article}

\usepackage[letterpaper,margin=1.12in,top=1in,bottom=1.04in]{geometry}
\usepackage{amsmath,amsthm,amssymb,array,booktabs}
\usepackage[hidelinks,bookmarksnumbered]{hyperref}
\newcommand{\AuthorNames}{Zetong Zhu, Jiankang Ren}
\hypersetup{pdftitle={General Arithmetic Circuit Lower Bounds for the Nisan-Wigderson Polynomial},
  pdfauthor={\AuthorNames},pdfsubject={Computational complexity, algebraic complexity theory}}
\newcommand{\code}[1]{{\ttfamily\detokenize{#1}}}
\newcommand{\pinned}{https://github.com/openai/math/blob/d8a83e95f2784780115951f4e26343f0de305676/lean/OAI}
\newcommand{\src}[3]{\href{\pinned/#1.lean\#L#2}{\code{#3}}}
\newcommand{\booksrc}[3]{\src{LinearAlgebra/SpectralBooks/#1}{#2}{#3}}
\newcommand{\hiersrc}[3]{\src{Hierarchy/#1}{#2}{#3}}
\newtheorem{theorem}{Theorem}[section]
\newtheorem{lemma}[theorem]{Lemma}
\newtheorem{claim}[theorem]{Claim}
\newtheorem{proposition}[theorem]{Proposition}
\newtheorem{corollary}[theorem]{Corollary}
\theoremstyle{definition}
\newcommand{\F}{\mathbb F}
\newcommand{\R}{\mathbb R}
\newcommand{\K}{\mathbb K}
\newcommand{\E}{\mathbb E}
\newcommand{\NW}{\mathrm{NW}}
\newcommand{\size}{\operatorname{size}}
\newcommand{\rk}{\operatorname{rank}}
\newcommand{\cl}{\operatorname{cl}}
\newcommand{\ip}[2]{\langle #1,#2\rangle}
\newcommand{\norm}[1]{\lVert #1\rVert}
\newcommand{\ind}{\mathbf 1}
\newcommand{\diag}{\mathcal D}
\newcommand{\cB}{\mathcal B}

\allowdisplaybreaks[1]
\title{General Arithmetic Circuit Lower Bounds\\[3pt] for the Nisan--Wigderson Polynomial}
\author{\AuthorNames\\[3pt]
  \normalsize Dalian University of Technology\\[1pt]
  \small\texttt{930937337@mail.dlut.edu.cn} (Zetong Zhu)}
\date{}

\makeatletter
\renewcommand{\@maketitle}{\par
  \begingroup\centering
  {\LARGE\@title\par}
  \vspace{7pt}
  {\large\@author\par}
  \endgroup}
\makeatother

\newcommand{\Top}{\operatorname{Top}}
\newcommand{\ent}{\mathsf{H}}
\newcommand{\mi}{\mathsf I}
\newcommand{\cA}{\mathcal A}

\newcommand{\cI}{\mathcal I}
\newcommand{\eps}{\varepsilon}
\newcommand{\Boxt}{\boxtimes}
\newcommand{\Pos}[1]{\left[#1\right]_+}
\newcommand{\spt}{\operatorname{supp}}
\newcommand{\Var}{\operatorname{Var}}

\begin{document}
\maketitle

\begin{abstract}
Let $q$ be a prime power and let $d\leq q$ tend to infinity through even
integers. Over every field, we prove a lower bound of $q^{(1/2-o(1))\sqrt
d}$ gates for general fan-in-two arithmetic circuits computing the
Nisan--Wigderson polynomial at any $d$ distinct evaluation points in
$\mathbb F_q$, provided $d\sqrt{\log d}=o(\log q)$. Affine inputs are free.
The lower bound remains $q^{\Omega(\sqrt d)}$ when $d\sqrt{\log d}=O(\log
q)$ and is superpolynomial in $dq$ whenever $(\log d)^{3/2}=o(\log q)$.
These bounds hold even after projecting onto the coefficients of monomials
containing exactly one variable from each block and taking the Zariski
closure. For exact computation and the full Zariski closure, we obtain a
superpolynomial lower bound for every growing even degree. All bounds extend
to arbitrary nonzero weights on word sets with unique completion from any
half of the coordinates.

We establish an entropy lower bound for Euclidean tensor prices on arbitrary
weighted supports. A secret-sharing construction based on Gaussian medians,
combined with a three-part circuit decomposition, yields the leading
constant $1/2$. A decomposition into many disjoint sets of blocks extends
the superpolynomial lower bound to smaller alphabets.
\end{abstract}

\section{Introduction}\label{sec:intro}

How much can an arithmetic circuit save by using different partitions of
the variables at different gates? The Nisan--Wigderson polynomial gives
a particularly simple instance of this question. Let $q$ be a prime
power, let $2\le d=2r\le q$, and fix distinct $\xi_1,\ldots,\xi_d\in\F_q$.
On $d$ blocks of $q$ variables each, put
\begin{equation}\label{eq:nw}
 \NW_{q,d,\xi}(X)=
 \sum_{\substack{f\in\F_q[z]\\ \deg f<r}}\ \prod_{i=1}^d X_{i,f(\xi_i)} .
\end{equation}
Across any partition into two halves, its coefficient matrix is a
permutation matrix of order $q^r$. Indeed, the values on either half
determine $f$ by interpolation. A circuit, however, can add products
that use different partitions. A product of rank one across its own
partition can have full rank across another.

We count binary additions, subtractions and multiplications, with
affine inputs free. Constants, fan-out, depth and intermediate degrees
are unrestricted. The computation field $\F$ is arbitrary and need
not contain $\F_q$. All logarithms are to base two unless written
$\ln$. Put $w=\log q$.

\begin{theorem}\label{thm:main}
As $d$ tends to infinity through even integers with
$d\sqrt{\log d}=o(w)$, uniformly in $\F$ and $\xi$,
\[
                  \size_\F(\NW_{q,d,\xi})
                         \ge q^{(1/2-o(1))\sqrt d}.
\]
It suffices to match the coefficients of the monomials containing
exactly one variable from each block.
\end{theorem}

\subsection{Main results}\label{sec:results}
We give the full range of the bounds in a common model. Let $\Sigma$
be any alphabet of size $q$. Suppose $C\subseteq\Sigma^d$ satisfies
\begin{equation}\label{eq:completion}
      C\longrightarrow\Sigma^I,\quad c\longmapsto c_I
           \text{ is bijective for every } I\in\cI:=\binom{[d]}r.
\end{equation}
We call this property \emph{unique completion}. For arbitrary
$\lambda_c\in\F\setminus\{0\}$ write
\[
       F_{C,\lambda}=\sum_{c\in C}\lambda_c\prod_i X_{i,c_i},
       \qquad Y(c)=\begin{cases}\lambda_c&c\in C,\\0&c\notin C.\end{cases}
\]
For \eqref{eq:nw} the words are the evaluation vectors, and all weights
are one. The \emph{projected closure} retains just the $q^d$
coefficients indexed by $\Sigma^d$ before taking the Zariski closure
of the size-$s$ outputs. The \emph{full closure} retains all coefficients.
We take both closures over an algebraic closure of $\F$.

\begin{theorem}[Projected outputs]\label{thm:ranges}
Suppose $Y$ lies in the projected closure for size $s$. Theorem~\ref{thm:main}
holds with $s$ in place of $\size_\F(\NW_{q,d,\xi})$. More generally,
there is an absolute constant $c>0$ such that, for $d\ge4$,
\begin{equation}\label{eq:range}
 (1+\log_q s)^2\ge
 \frac{c d}{1+\eta\log(2+\eta)},\qquad
 \eta=\frac{dW_d}{w},\quad W_d=\sqrt{2\pi}\,\E\max_{i\le d}G_i ,
\end{equation}
where the $G_i$ are independent standard normal variables. In particular,
\begin{itemize}\setlength{\itemsep}{1pt}
\item for every fixed $A>0$, if $d\sqrt{\log d}\le Aw$, then
$s>q^{c_A\sqrt d}$ for some $c_A>0$ and all sufficiently large $d$,
\item if $(\log d)^{3/2}=o(w)$, then $s>(dq)^B$ eventually for every
fixed $B>0$.
\end{itemize}
\end{theorem}

For exact computation we can fix some blocks to constants.
This gives a bound even when the cost of summing over partitions
exceeds what we can save on a single product. Set
\[
 D_*=\min\{d,w/\sqrt{\log w}\},\qquad
 A_0=\sqrt{4\pi\ln 2},\qquad c_*=\frac{\sqrt5}{9\sqrt{8A_0}} .
\]
We use $D_*$ only for $d\ge4$.

\begin{theorem}[All growing even degrees]\label{thm:all}
If $F_{C,\lambda}$ lies in the full closure for size $s$, then
\begin{equation}\label{eq:all}
 \log_q s\ge (c_*-o(1))\sqrt{D_*}\quad(d\to\infty),\qquad
 \log_q s\ge \frac{\sqrt{D_*}}{100}\quad(D_*\ge512).
\end{equation}
Here $c_*\simeq 0.051132$. Both bounds apply to exact computation.
\end{theorem}

Since $D_*\to\infty$ and $dq\le q^2$, the exact lower bound is
superpolynomial in the number of variables for every growing even
$d\le q$. The distinction between the two closures matters here.
Substituting one for variables in discarded monomials can change
the coefficients that remain.

\subsection{Proof overview}\label{sec:overview}

\paragraph{A common comparison for different partitions.}
We use the Euclidean geometry of the asymptotic spectrum of
tensors~\cite{ETG,Lean,Paths}. Assign one point in Euclidean space to
each index of a tensor. The resulting price is monotone under linear
maps performed separately at the points. Sharing a $q$-valued index
between points at distance $a$ costs $aw$. For a sum of $M$ tensors
at the same output points, the price is at most the largest individual
price plus the mean width of the output points times $\log M$.
All partitions are thus compared at the same outputs, even though
each summand can use its own intermediate points.

Take the unit coordinate vectors as outputs. Producing the whole
tensor at the origin and sending one symbol to each output costs
$dw$. Unique completion gives a lower bound of $(d-a_d)w$, where
$a_d\to\pi/4$. To see why a constant loss matters, consider a
product across two equal halves. Moving the two production points
from a common center towards the respective centroids saves only
$O(w)$ on the output symbols. The two points are then
$O(1/\sqrt d)$ apart. A connecting index of size $s$ costs
$O((\log s)/\sqrt d)$, precisely the scale of the saving when
$\log_q s$ is of order $\sqrt d$.

\paragraph{Removing the loss at the origin.}
We first prove an entropy bound for an arbitrary weighted support.
Order the indices by their projections onto a Gaussian direction.
The bound weights each projection by the conditional entropy of
the corresponding symbol given the earlier symbols. We use it
to analyze an encoding of each letter into several shares.
Reading the shares in decreasing order of projection, we first
recover the letter in block $i$ at height
\[
                  G_i-\operatorname{median}_{j\ne i} G_j .
\]
Exactly half the heights are positive. At height zero the recoverable
letters therefore form an information set. As a result, the entropy
bound for the encoded target meets the cost of producing it at the
origin. Moving the production points now yields a saving with no
constant deficit. An expansion into three parts shares a single gate
index among three points. The semiperimeter of their triangle gives
the cost of this index and leads to the coefficient $1/2$.

\paragraph{Paying for the choice of partition.}
The cost $O(d\sqrt{\log d})$ of choosing a three-part partition is
negligible compared with $w$ in Theorem~\ref{thm:main}. For smaller
alphabets we need a larger saving per summand. We extract many
disjoint sets of blocks from the circuit. Each set uses one of at
most $s+s^2$ local tables. The remaining computation can depend on
all their indices, but the choice of the sets is charged only once.
Each set saves a fixed fraction of $w$. Varying the minimum set size
gives \eqref{eq:range}.

\paragraph{Fields and limits.}
The geometric existence theorem we use concerns prime fields.
We expand tensor powers with integer coefficients and transfer
a system of linear equations prescribing the support. At least
half the words survive. This suffices for both comparisons, even
when the target is only a point of the projected closure. Tensor
powers enter after decomposing the circuit. We never assume an
upper bound on the circuit size of a regrouped tensor power.

\subsection{Related work}
Nisan and Wigderson~\cite{NW} used partial derivatives to prove
lower bounds for restricted arithmetic circuits. Kayal, Saha and
Saptharishi~\cite{KSS} used graphs of low-degree polynomials for
regular formulas. We use the degree cutoff $d/2$ of
\cite[Section~3.1]{BDS} and \cite[Definition~2.6]{CKSS}, writing the
distinct evaluation points explicitly. All numbered references to
\cite{CKSS} refer to its full version. Chatterjee, Kush, Saraf and
Shpilka~\cite[Theorems 1.4 and 1.6 and the discussion following
Theorem 1.6]{CKSS} give lower bounds for sums of ordered programs,
including superpolynomial total width for $d=\omega(\log q)$.
Corollary~\ref{cor:abp} answers the question posed in~\cite[Section~4]{BDS}
for growing even degrees $d=O(\log q/\log\log q)$.

OpenAI's circuit bounds for paths, trees and grids use Euclidean
prices to compare products across different partitions~\cite{Paths}.
We use their two-site construction, balanced decomposition and
prefix argument. The simultaneous use of several local factors is
also related to the partition ranks studied by Brand, Kaski and
Wang~\cite{BKW}. For the three-part expansion, closely related
constructions with a shared gate label and a circumcircle appear
in the work on clique polynomials~\cite[Lemmas VII.18.3--4]{Clique}.
Our estimates depend on how the same gate or pair of gates can be
used across many assignments of blocks.

For the indicator of a subgroup of a product of finite abelian
groups, the Gaussian cut formula of OpenAI~\cite[Theorem A.1]{ATG}
determines the price exactly. See also~\cite{Diao} for finite group
codes. We use this equality for auxiliary encodings. The target
itself may have no group structure, may carry arbitrary nonzero
weights and, after transfer to a prime field, may have lost half its
support. Our one-sided entropy bound applies to all these cases.
It combines the geometric argument of~\cite[Appendix A]{ATG} with
the Slepian--Wolf coding principle~\cite{SW}. The encodings use the
monotone-formula construction of Benaloh and Leichter~\cite{BL}.

Dolotov and Gorev~\cite{DG} establish VNP-completeness for a
full-length Nisan--Wigderson family with a different degree cutoff.
Our lower bounds apply directly to the half-degree evaluation family
at arbitrary distinct points and extend to weighted word sets
satisfying \eqref{eq:completion}.

\paragraph{Organization.}
Sections~\ref{sec:prelim}--\ref{sec:circuits} give the common
comparison and the circuit decompositions. Section~\ref{sec:simplex}
proves \eqref{eq:range} and the explicit finite bound by placing
whole blocks at the vertices of a simplex. Sections~\ref{sec:entropy}--\ref{sec:sharp}
prove the leading constants by changing the output indices.
Section~\ref{sec:limits} examines the limitations of these arguments.
The appendices give two further finite comparisons and describe
the precise scope of the Lean proofs.

\section{Preliminaries and comparison over prime fields}\label{sec:prelim}
\subsection{Circuits, outputs and closures}\label{sec:models}
Write $[d]=\{1,\ldots,d\}$ and $\log_q u=\log u/w$.
The variables are $X_{i,a}$ for $i\in[d]$ and $a\in\Sigma$.
For the evaluation family, $\Sigma=\F_q$. The zero polynomial is
included in \eqref{eq:nw}. Two polynomials of degree less than $r$
that agree at $r$ distinct points are equal, since their difference
would otherwise have more roots than its degree. There are $q^r$
choices on both sides of \eqref{eq:completion}, so this proves
bijectivity.

An arithmetic circuit over $\F$ is a finite directed acyclic graph
with one output. Each input is an affine linear form
$b+\sum_{i,a}b_{i,a}X_{i,a}$ over $\F$. Each operation gate has two
ordered incoming edges and computes $+$, $-$ or $\times$ in the
commutative polynomial ring $\F[X]$. Both edges may come from the
same predecessor. Gates can feed arbitrarily many later gates. Size
is the number of operation gates, and depth is the maximum number
of operation gates on an input-to-output path. We impose no bound on
depth, intermediate degrees or constants. Equality means formal
polynomial equality, including over finite fields. We write
$\size_\F(F)$ for the minimum size of a circuit computing $F$.

Let $\K$ be an algebraic closure of the computation field $\F$.
Every circuit over $\F$ also operates over $\K$. For $F\in\K[X]$ put
\begin{equation}\label{eq:coef}
 A(F)=\sum_{a\in\Sigma^d}
 \left[\prod_{i=1}^d X_{i,a_i}\right]F\,
       \mathbf e_{a_1}\otimes\cdots\otimes\mathbf e_{a_d}
       \ \in\ \bigotimes_{i=1}^d \K^{\Sigma}.
\end{equation}
The brackets extract a monomial coefficient. The vectors $\mathbf e_a$
are formal basis vectors indexed by letters. No embedding
$\F_q\to\K$ is needed. A tensor has one index per block. For
$U\subseteq[d]$, write $\overline U=[d]\setminus U$ and let
$\rk_U T$ be the matrix rank over $\K$ after using the indices in
$U$ for the rows and the remaining indices for the columns.
Equivalently, $\rk_U T$ is the least $R$ such that
$T=\sum_{\ell=1}^R L_\ell\otimes R_\ell$ across this bipartition,
with the indices restored to their original order.

We write $\cl(\mathcal A_s)$ for the Zariski closure of
\[
 \mathcal A_s=\{A(F):F\text{ is computed by a circuit of size at most }s
                         \text{ over }\K\}.
\]
Here $s$ is a nonnegative integer. We fix $q,d$ and the block labels,
allow all circuit graphs of size at most $s$, and take the closure
in the $q^d$-dimensional space over $\K$. A tensor lies in this
closure if every polynomial over $\K$ in the table entries vanishing
on $\mathcal A_s$ also vanishes there. We discard all other coefficients
before taking the closure. This is an algebraic condition and specifies
no tolerance in a norm.

For the full closure take the coefficient vector of the entire
polynomial in any finite set of monomials containing the supports of
the target and all outputs under consideration. Monomials of total
degree at most $\max(d,2^s)$ suffice, since each gate can at most
double the largest degree so far. Enlarging this set amounts to
padding with zeros. An affine substitution is linear on coefficient
vectors in fixed finite formats, and it preserves the circuit model.
It therefore sends a full-closure point into the corresponding full
closure. Extracting a fixed list of coefficients has the same
continuity property.

For any $B\subseteq[d]$ put
\[
 A_B(F)(y)=\left[\prod_{i\in B}X_{i,y_i}\right]F,\qquad y\in\Sigma^d.
\]
We regard $A_B(F)$ also as a function on $\Sigma^B$. In particular,
$A_\varnothing(F)$ is the constant term. We use repeatedly the identity
\begin{equation}\label{eq:product}
 A_B(FG)=\sum_{D\subseteq B} A_D(F)\,A_{B\setminus D}(G).
\end{equation}
The set of blocks supplied by $F$ specifies both monomials in the
factorization, each with multiplicity one. Exponents add and are
nonnegative, so terms with extra variables or repeated blocks cannot
contribute. This observation allows us to work directly with the
given circuit even when intermediate degrees are large.

\subsection{Euclidean tensor prices}\label{sec:price}
Fix a coefficient field and a finite set $S$ of sites. A tensor on $S$ has one
finite-dimensional vector space at each site. To place an array $T$
with indices $1,\ldots,m$ according to a list $y\in S^m$, take the
tensor product of the index spaces assigned to each site. An empty
product is the one-dimensional scalar space. We denote the grouped
tensor by $T[y]$. A local operation applies one linear map at each
site to its entire grouped space. The tensor product of two tensors
on $S$ pairs their spaces at each site. Their direct sum uses the
direct sum of the two spaces at each site and has no mixed blocks.

A normalized spectral point $\phi$ assigns nonnegative real values
to these tensors. It takes zero to zero and the scalar unit to one,
is additive under direct sums and multiplicative under tensor
products, and cannot increase under local operations
(\booksrc{Spectrum}{20-L23}{normalizedSpectrum} in~\cite{Lean}). In particular,
it is unchanged under invertible local maps. Each nonzero tensor
has value at least one, since local coordinate functionals can select
a nonzero entry and one functional can rescale it to one.

For $\varnothing\ne A\subseteq S$, write
$\diag_A(Q)=\sum_{j=1}^Q\bigotimes_{u\in A}\mathbf e_j$, with
trivial factors elsewhere. We call this a diagonal on $A$.
For $A$ in Euclidean space put
\[
 h_A(g)=\max_{v\in A}\ip gv,\qquad W(A)=\sqrt{2\pi}\,\E h_A(G).
\]
Here $G$ is a standard Gaussian vector in the ambient space.
The maximum of a linear functional on a finite set agrees with its
maximum on the convex hull. Also,
$\max(a,b)=(a+b+|a-b|)/2$ and
$\E|\ip{G}{u-v}|=\sqrt{2/\pi}\norm{u-v}$ give
$W(\{u,v\})=\norm{u-v}$.
Thus $W(S)>0$ if $|S|\ge2$. Write
\[
 H(T;y)=W(S)\log\phi(T[y])\quad(T\ne0),\qquad H(0;y)=0 .
\]
We omit $y$ when the placement is understood. Products of nonzero
tensors have additive prices. For arbitrary factors the price of a
product is at most the sum of their prices, since the prices are
nonnegative and a zero factor gives zero.

We need prices that are consistent as we add and remove auxiliary
sites. We state the external input in this form. An \emph{ordinary}
system below is a spectral placement price system in the sense of
\cite{Lean}, without any assumption of homogeneity in the positions
for arbitrary tensors.

\begin{theorem}[Euclidean prices {\cite{ETG,Lean}}]\label{thm:finite-prices}
For every prime $p$ and finite-dimensional Euclidean space $E$ there
is an ordinary system of prices on $E$ over $\F_p$. In every such
system, on each finite set $S$ of at least two distinct sites one
normalized spectral point gives the prices of all tensors placed in
$S$ as above. Prices agree under enlargement of $S$. A binary diagonal
on any nonempty finite $A$ costs $W(A)$, and coincident indices
may be grouped. The price of a fixed tensor is jointly convex in its
list of positions and satisfies
\begin{equation}\label{eq:transport}
 |H(T;y)-H(T;z)|\le\sum_i \|y_i-z_i\|\log D_i
\end{equation}
for index dimensions $D_i\ge1$. A tensor placed at a single site has
price zero.
\end{theorem}

\begin{proof}[Derivation from the external results]
We give the dependence on the prime-field existence theorem explicitly.
\emph{Existence and dimension.}
An ordinary spectral flat on a Euclidean space $E$ assigns a real
price $P_0(T;y)$ to each finite tensor and each placement in $E$
(\booksrc{SpectralSpace}{44-L63}{SpectralPlacementPrices}).
The price is zero for the zero tensor or when all indices coincide.
It is unchanged by grouping indices at common sites. A binary
diagonal on a pair costs the distance, and on a list it costs at
least the diameter. Moving indices of dimensions $D_i\ge1$ changes
the price by at most $\sum_i\|y_i-z_i\|\log D_i$. On each injective
list of at least two sites a single normalized spectral point gives
all nonzero prices as log values scaled by the binary diagonal price
of that list.

OpenAI's \hiersrc{PrimeFlats}{15-L16}{OAI.Hierarchy.prime_flats}
asserts that for every prime $p$ and every integer $n\ge1$ there is
a $D\ge n$ with an ordinary spectral flat on $\R^D$ over $\F_p$.
The dimension may depend on $p$. Identify $E$ with $\R^d$, set $n=\max\{d,1\}$, and embed $\R^d$ in
$\R^D$ by adjoining zeros. Composing each placement with the embedding
preserves distances, grouping and injectivity. All the stated laws
therefore hold for the resulting system $P_0$ on $\R^d$
(\booksrc{SpectralSpace}{69-L79}{pullback}).

\emph{Calibration.}
Let $\delta(A)$ be the price under $P_0$ of the binary diagonal on
the distinct sites of $A$, and put $\delta(\varnothing)=0$.
The theorem \booksrc{FlatLaw}{21-L25}{flatDiagonalLaw} identifies
$\delta(A)$ with $W(A)$ for every nonempty finite subset of a convex
domain in a finite-dimensional real inner product space with its
Borel structure, provided the five diagonal laws below hold. Take the
domain to be $\R^d$. The following four laws for ordinary flats are
proved in~\cite{Lean}.
\begin{itemize}
\setlength{\itemsep}{2pt}
\item If $A\subseteq B$, then $\delta(A)\le\delta(B)$
(\booksrc{DiagonalMonotonicity}{25-L33}{diagonal_mono}).
\item If $A\cap B\ne\varnothing$, then
$\delta(A\cup B)+\delta(A\cap B)\le\delta(A)+\delta(B)$
(\booksrc{IntersectingSubmodularity}{28-L33}{intersectingSubmodular}).
\item $\delta(\{u,v\})=\|u-v\|$ even if $u=v$
(\booksrc{SpectralDiagonal}{71-L80}{diagonal_pair}).
\item The price $\delta(\{u,v,z\})$ is at most the semiperimeter of
the triangle with vertices $u,v,z$\newline
(\booksrc{TriangleSemiperimeter}{39-L42}{diagonal_triangle_le_half_perimeter}).
\end{itemize}
The fifth law is joint convexity. For any two nonempty lists of equal
length and $0\le t\le1$ we need
\[
 \delta(\{(1-t)y_i+tz_i\}_i)
 \le (1-t)\delta(\{y_i\}_i)+t\delta(\{z_i\}_i).
\]
Apply \booksrc{ConvexOnPrice}{14-L36}{convexOn_price}, which gives
convexity in the whole placement of a fixed finite tensor in a real
normed space. Use one binary diagonal indexed by the endpoint pairs
$(y_i,z_i)$. Its price on each of the three lists is the price on
the image set by \booksrc{SpectralDiagonal}{51-L56}{price_binaryDiagonal_eq}.
Indeed a repeated label at one site can be copied by sending each
basis vector to its tensor power and recovered by a linear left
inverse. This checks all five laws and gives $\delta(A)=W(A)$.
This argument adapts \hiersrc{BallWidth}{19-L37}{diagonal_eq_meanWidth}
to an ordinary flat. We impose no scaling law on the price of a
general tensor.

\emph{One point for all placements.}
Apply \booksrc{SpectralSpace}{89-L102}{normalized_group} to the
inclusion of $S$ into $\R^d$. It gives $\delta(S)>0$ and one $\phi$
such that for every finite index set, every map $y$ from it to $S$,
and every nonzero tensor $T$ on those indices,
\[
             P_0(T;y)=\delta(S)\log\phi(T[y]).
\]
Indeed, group at $S$ first, then use the representation on the
injective list of sites. This allows empty groups and repetitions.
As $\delta(S)=W(S)$, the price is exactly $H(T;y)$. The convexity assertion
for general tensors is the same \code{convexOn_price} theorem.
The transport estimate is the movement bound for $P_0$ above.
\end{proof}

In what follows we fix one such system whenever the prime is fixed.
In particular, when applying a sum inequality at the output sites,
we can use their width even if we use additional sites to construct
the summands.

\begin{lemma}[Diagonal and sum bounds]\label{lem:sum}
For integers $Q\ge1$ and nonempty $A\subseteq S$,
\begin{equation}\label{eq:diagonal}
                         H(\diag_A(Q))=W(A)\log Q.
\end{equation}
For tensors $T_1,\ldots,T_t$ in a common format on $S$, $t\ge1$,
\begin{equation}\label{eq:add}
              H\left(\sum_{j=1}^tT_j\right)
                 \le \max_j H(T_j)+ W(S)\log t.
\end{equation}
\end{lemma}
\begin{proof}
Tensoring diagonals on $A$ multiplies their alphabet sizes.
Simultaneously restricting the alphabet at the sites of $A$ cannot
increase the price. For $m_k=\lfloor k\log Q\rfloor$ use
$2^{m_k}\le Q^k\le 2^{m_k+1}$ to get
\[
      m_kW(A)\le kH(\diag_A(Q))\le (m_k+1)W(A).
\]
Divide by $k$ and let $k$ tend to infinity. This proves
\eqref{eq:diagonal}, including the case of unused sites.

To prove \eqref{eq:add}, form the direct sum of the $T_j$ on all
of $S$. At a site with output space $U$, the map
$\bigoplus_{j=1}^t U\to U$ adding the components produces the
ordinary sum when applied at every site. Thus
$\phi(\sum_jT_j)\le\sum_j\phi(T_j)\le t\max_j\phi(T_j)$.
Take logarithms when the sum is nonzero. If it vanishes, use
nonnegativity of the prices.
\end{proof}

For a nonzero sum the same proof gives the more precise inequality
\begin{equation}\label{eq:weightedadd}
 2^{H(\sum_j T_j)/W(S)}
       \le \sum_{j:T_j\ne0} 2^{H(T_j)/W(S)}.
\end{equation}
For three points the width is their semiperimeter. Indeed, for three
real numbers the sum of the three pairwise absolute differences
is twice their range. Apply this identity to the three Gaussian
projections, use symmetry to replace the expected range by twice
the expected maximum, and use the absolute first moment above.

\subsection{Sums of tensor networks}\label{sec:transfer}
The same transfer argument will be used for two sites, three sites
sharing a single index, and a collection of sites whose number can
grow with $d$. We describe it once for all these cases.

A network has finitely many vertices. Each external index $i$ is
assigned to a vertex $v(i)$. An internal edge $e$ is a nonempty set
of vertices sharing a label in $[s_e]$. Distinct edges have independent
labels, and parallel edges are allowed. For each vertex take a table
in its external indices and incident labels. Multiply the tables
and sum over the internal labels. In particular, a single edge
between two vertices represents a matrix of rank at most $s_e$.
A single edge on three vertices represents a sum of $s_e$ products
of three factors with one common summation index.

For a fixed finite list of networks indexed by $\nu$, let $\mathcal N$
consist of sums of one tensor from each network, with arbitrary vertex
tables over $\K$. A zero term is always allowed. All terms have the
same external format. For an array $T$ we write $T^{\Boxt n}$ for
the tensor power with the $n$ copies of each external index grouped.
Its entries are products of the $n$ corresponding entries of $T$.

\begin{lemma}[Transfer of a network sum]\label{lem:descent}
Let $Y\in\cl(\mathcal N)$ have nonempty support $C$. For every $n\ge1$
there are a prime $p$ and an array $Z_n$ over $\F_p$ supported in $C^n$
with at least $|C|^n/2$ nonzero entries. It has an expansion indexed
by lists $(\nu_1,\ldots,\nu_n)$, with at most $(n+1)^b$ terms per
list, where $b$ is the total number of entries in the vertex tables
of the original list of networks. Each term is a tensor product with one factor
for each network $\nu$ that occurs in the list. If it occurs
$n_\nu$ times, its factor has the same network structure, with
strings of length $n_\nu$ as external indices and edge labels.
Each vertex table may depend jointly on all $n_\nu$ copies. In positive characteristic one may use
that same characteristic. In characteristic zero every sufficiently
large prime works for fixed $n$.
\end{lemma}
\begin{proof}
Give every entry of each vertex table its own indeterminate and let
$T$ denote the resulting universal sum. In expanding $T^{\Boxt n}$,
choose one network in each copy and group equal choices. Each
indeterminate has exponent at most $n$, so there are at most
$(n+1)^b$ monomials per list. The variables of different vertices
and different network types are disjoint. Thus for a fixed monomial,
its coefficient is obtained by taking the corresponding coefficient
at each vertex of the grouped network and then contracting.
More explicitly, for each fixed list of incident strings the local
coefficient records whether the product of the $n_\nu$ selected
entries is the prescribed local monomial. Summing over the internal
strings retains any multiplicities as integers. The label space
on $e$ has size $s_e^{n_\nu}$. Finally restore the order of copies
separately at every external index. Denote all the integer coefficient
arrays so obtained by $B_j$.

For any set $\mathcal A$ in a fixed finite coordinate space over
$\K$ and $Y\in\cl(\mathcal A)$, one has
\[
 Y^{\otimes n}\in\operatorname{span}_{\K}\{T^{\otimes n}:T\in\mathcal A\}.
\]
Indeed, any linear form $\ell$ annihilating this span gives a
polynomial $T\mapsto\ell(T^{\otimes n})$ vanishing on $\mathcal A$,
hence at $Y$. A vector outside a subspace can be separated from it
by a linear form. This is the power argument of
\cite[Lemma~2.1]{ETG}, formalized as
\booksrc{PowerSpan}{43-L47}{coordinatePower_mem_span_of_closure}
in~\cite{Lean}. For $\mathcal A=\mathcal N$, the
expansion above puts every $T^{\otimes n}$ in the span of the
$B_j$. Consequently $Y^{\otimes n}$ belongs to that span too.

\emph{Retaining support.}
For each $a\in C^n$, impose the equations
\[
       \sum_j \beta_j B_j(z)=0\quad(z\notin C^n),
        \qquad \sum_j \beta_j B_j(a)=1 .
\]
They have a solution over $\K$ by rescaling the preceding expansion
by the inverse of $Y^{\otimes n}(a)$. All entries of the system are
integers. Row reduction over the prime subfield cannot give an
inconsistent row, since it would remain inconsistent over $\K$.
In characteristic zero choose a rational solution for every $a$
and avoid the finitely many primes dividing their denominators.
All the systems then have solutions over one common $\F_p$.

In the $\F_p$-span of the $B_j$ take the subspace of arrays vanishing
outside $C^n$. Evaluation at each $a\in C^n$ maps it onto $\F_p$.
Every fiber has the same size, so a uniform member is nonzero there
with probability $1-1/p$. By linearity of expectation its expected
support size is $(1-1/p)|C|^n\ge|C|^n/2$. Take a member attaining
at least this expectation and absorb each scalar coefficient into
one nonempty group of its term. This preserves the network formats.
\end{proof}

\begin{proposition}[Comparison at the output sites]\label{prop:compare}
Let $Y$ and $Z_n$ be as in Lemma~\ref{lem:descent}. Apply a fixed
linear map to each external index, possibly replacing it by several
indices. Use the same maps in every copy and write $U_n$ for the
resulting transformation. The maps may be chosen over the prime field
after transfer. Place the new external indices at a list $x$ of
width $W_x>0$, grouping corresponding copies. Suppose $U_n Z_n\ne0$
and the factor of type $\nu$ in each transformed term costs at most
$n_\nu B_\nu$. Then
\begin{equation}\label{eq:master}
  H(U_n Z_n;x)\le W_x b\log(n+1)
           + n W_x\log\left(\sum_\nu 2^{B_\nu/W_x}\right).
\end{equation}
In particular, if there are $M$ networks, the second term is at most
$n(\max_\nu B_\nu+W_x\log M)$.
\end{proposition}
\begin{proof}
Each nonzero product has price at most $\sum_\nu n_\nu B_\nu$,
since restoring the copies is local. Apply \eqref{eq:weightedadd}
on the output sites. Summing the bound over all lists gives
$(n+1)^b(\sum_\nu 2^{B_\nu/W_x})^n$ before taking logarithms.
\end{proof}

To obtain $B_\nu$, place the vertices at points $y_v$ and first pay
\[
                  \sum_e W(\{y_v:v\in e\})\log s_e
\]
for the internal diagonals. For untransformed outputs at $x_i$,
also pay $w\sum_i\|x_i-y_{v(i)}\|$ for the external wires. Contracting
their incident registers against the vertex tables is local.
More generally, a linear map on an index can be supplied as its array
of coefficients, placing its input at $y_{v(i)}$ and its outputs at
the prescribed points. Contract that input at the vertex. This works
unchanged for a grouped factor of $n_\nu$ copies, using $n_\nu$
copies of each map and one joint contraction at the vertex.
All parameters of the original networks are fixed as $n\to\infty$.
In particular, the number $b$ in \eqref{eq:master} need not be small.

\section{Circuit decompositions}\label{sec:circuits}

A cut that works for one product need not work for the next. We
will keep a separate term for each partition of the blocks, but
collect all uses of a given gate within that partition. We start
with the two-part case because it also gives the branching program
bound. Two refinements serve different purposes. Three parts allow
a common gate index at three sites. Many parts give a saving at
each of a large number of sites.

\subsection{Balanced bipartitions}
A set $U\subset[d]$ is balanced if $d/3<|U|\le 2d/3$. Write
$\cB_d$ for the collection of these sets.

\begin{lemma}[One outer product per gate and cut]\label{lem:balanced}
If $d\ge4$ and a circuit of size $s$ computes $F$, then
\[
       A(F)=\sum_{U\in\cB_d} T_U,\qquad \rk_U T_U\le s .
\]
\end{lemma}
\begin{proof}
Let $P_v$ be the polynomial at operation gate $v$. Consider the space
$\mathcal M$ of all arrays that can be written as
\begin{equation}\label{eq:contexts}
             \sum_{U\in\cB_d}\sum_v A_U(P_v)(y)\,h_{U,v}(y_{\overline U}),
\end{equation}
where every $h_{U,v}$ is an arbitrary function on the complementary
blocks. This is a vector space, since coefficients of the same
$(U,v)$ can be added or scaled. We use this space to implement the
balanced-gate idea of~\cite[Lemma~4.2]{Paths} directly on the selected
coefficients.

For every input or gate polynomial $P$, every $B$ with $|B|>d/3$,
and every function $h$ of $y_{\overline B}$, we show that $A_B(P)h$
belongs to $\mathcal M$. We argue in topological order.
For an affine input, $A_B(P)=0$ since $|B|\ge2$. For an operation gate
and $|B|\le 2d/3$, use the corresponding single pair in
\eqref{eq:contexts}. This leaves $|B|>2d/3$.
Addition and subtraction preserve the claim by linearity.
For a product, use \eqref{eq:product}. In each summand at least one
of $D$ and $B\setminus D$ has size greater than $d/3$.
If it is $D$, apply the induction hypothesis to the first child
with multiplier $A_{B\setminus D}(G)h$. This multiplier depends only
on $y_{\overline D}$. If it is $B\setminus D$, use the second child
with multiplier $A_D(F)h$. Thus every summand is in $\mathcal M$.

At the output take $B=[d]$ and $h=1$. A gate $v$ used on several
paths may supply the same factor $A_U(P_v)$ many times. For fixed
$(U,v)$ their sum is
$A_U(P_v)\bigl(\sum_j h^{(j)}_{U,v}\bigr)$, still a single outer
product since every multiplier depends only on $\overline U$.
Grouping by $U$ in \eqref{eq:contexts} now gives at most $s$ outer
products per cut. The number of paths never enters the bound.
\end{proof}

\subsection{Three parts with one common index}\label{sec:triple}

We use a variant of the decomposition in~\cite[Lemma~VII.18.3]{Clique}.
We stop at a product gate as soon as both children receive at most
half the blocks, allowing the outside set to be empty. Keeping the
same gate index in all three factors lets us merge two parts later
without increasing the rank across the remaining part.

\begin{lemma}\label{lem:triple}
Let $d\ge4$. The projected output of a size-$s$ circuit is a sum
over at most $3^d$ ordered partitions $(B_1,B_2,B_3)$, with
$|B_1|,|B_2|\le r$ and $|B_3|<r$. Each term has the form
\begin{equation}\label{eq:triple}
      \sum_{v=1}^s L_{v,B_1}(y_{B_1})R_{v,B_2}(y_{B_2})
                                      D_{v,B_3}(y_{B_3}).
\end{equation}
For fixed $v$, each of the three factors depends on the partition
only through its own set. The third set may be empty.
\end{lemma}
\begin{proof}
Starting at the output with $B=[d]$, expand $A_B$ while $|B|>r$.
At addition and subtraction gates follow both terms with their signs.
At a product use \eqref{eq:product}. If a child receives more than
$r$ blocks, it is unique. Follow that child, retaining the other
factor in the multiplier on the blocks left behind. If both receive
at most $r$, stop at the current product gate $v$. An affine input
encountered before stopping contributes zero.

Fix a gate $v$ and the set $B$ it receives. Sum the multipliers
over all paths reaching $v$ with this set. Since the choice of
path precedes the split of $B$ at $v$, the sum depends only on
$B_3=[d]\setminus B$ and its letters. At a stopping split the
other two factors are precisely the coefficient tables of the two
ordered predecessors on $B_1$ and $B_2$. This gives \eqref{eq:triple},
including the claimed independence, after padding unused gate indices
with zeros. The expansion terminates in reverse topological order.
Each assignment of blocks to the three parts specifies one partition.
\end{proof}

In particular, if we retain one specified part and fix its block set,
we may sum over any subcollection of the possible splits of the other
two parts. The resulting matrix across the retained part has rank at
most $s$. We will use this observation when one part is close to
half the blocks.

\subsection{Many disjoint sets of blocks}\label{sec:cells}

The next decomposition retains a bounded list of functions on
each set. Paths through the circuit can be long, but we can sum
their contributions once the initial gate, final gate and the blocks
used along the path have been fixed.

\begin{lemma}\label{lem:cells}
Let $2\le b\le d$ be an integer and $s\ge1$. For a given circuit of
size $s$, there are at most $s+s^2$ tables $L_{U,a}$ on each set
$U$ with $b\le |U|<3b$, such that its projected output is
\begin{equation}\label{eq:cells}
 \sum_{\mathcal U}\ \sum_{(a_U)_{U\in\mathcal U}}
    D_{\mathcal U}\big(y_{[d]\setminus\bigcup\mathcal U},(a_U)_U\big)
                  \prod_{U\in\mathcal U} L_{U,a_U}(y_U).
\end{equation}
Each $\mathcal U$ is a family of pairwise disjoint such sets, with
\[
          \frac{d+b}{4b}\le|\mathcal U|\le\lfloor d/b\rfloor .
\]
At most $(1+\lfloor d/b\rfloor)^d$ families are needed.
\end{lemma}
\begin{proof}
The first $s$ tables on $U$ are $A_U(P_v)$. We define the remaining
ones by paths from a gate $v$ towards its predecessors. Let $W$ be
the set of blocks used on the path so far, initially empty. While
$|W|<b$, at a sum or difference take either predecessor with the
corresponding sign. At a product choose either side and any set
$V\subseteq[d]\setminus W$ with $|V|<b$. Multiply the path weight
by the coefficient table of that side on $V$, replace $W$ by
$W\cup V$, and continue at the other predecessor. Count the two
positions separately even if their gates agree. Discard paths ending
at affine inputs. Stop at the first operation gate $z$ at which
$|W|\ge b$. Sum the products of all paths starting at $v$ and
stopping at $(z,U)$ to define $L_{U,(v,z)}$. This uses only $y_U$
and requires $b\le|U|<2b$. The topological order makes the sum
finite even for steps with $V=\varnothing$.

We claim that on any set $A$ with $|A|\ge b$ each gate has an
expansion of the form \eqref{eq:cells} on $A$, with
$4b|\mathcal U|\ge |A|+b$. Use strong induction on $|A|$.
An affine input gives zero, and if $|A|<3b$ one gate table suffices.
Suppose $|A|\ge3b$. Expand the path rules for the coefficient on
$A\setminus W$, now using $V\subseteq A\setminus W$. Before stopping
we have $|A\setminus W|>2b$. Thus a side with fewer than $b$ blocks
in \eqref{eq:product}, if present, is unique. Contributions that
follow such steps and stop at $(z,U)$ give exactly
\[
                    L_{U,(v,z)} A_{A\setminus U}(P_z),
                           \qquad U\subseteq A.
\]
Indeed, every set removed along a path is contained in its final
$U$. Requiring $U\subseteq A$ imposes all the needed restrictions
on earlier choices. At an affine input the remaining degree is at
least $|A|-(2b-1)>1$, so discarding that path was valid.
The remaining gate uses at least $b$ and fewer than $|A|$ blocks.
Applying induction and adjoining $U$ gives
$4b|\mathcal U|\ge 4b+|A|-|U|+b\ge |A|+b$.

If both sides at a product have at least $b$ blocks, apply induction
to both. Their sets are disjoint, so the lower bounds add to
$|A|-|W|+2b\ge |A|+b$. The accumulated multiplier depends only
on $W$ and joins the remaining function $D_{\mathcal U}$. These
cases exhaust the expansion. For a given family and list of table
indices we add the remaining functions, which proves the claim.
Take $A=[d]$ at the output. Disjointness gives the upper bound on
$|\mathcal U|$. Label the sets in each family by distinct numbers
from $1$ to $\lfloor d/b\rfloor$, using zero on all remaining blocks.
The nonempty positive label classes recover the family, proving the
count.
\end{proof}

Each family gives a star with one leaf for each $U$. The center
reads the remaining letters and all the indices $a_U$. Only the
index $a_U$ is needed at leaf $U$. We can use the same list of
families for every circuit, padding the list with zero terms.
For an upper bound on price we may even allow independent leaf
tables in different families. The bound on their number for a
fixed set is what permits the grouping in \eqref{eq:cells}.

\section{Bounds from the simplex}\label{sec:simplex}

Let $e_1,\ldots,e_d$ be the coordinate vectors in $\R^d$, put
$P=\{e_1,\ldots,e_d\}$, $W_d=W(P)$, and write $H_P(T)$ for the
price at $(e_1,\ldots,e_d)$. For any nonempty $B\subseteq[d]$ put
\[
 \mu_B=\frac{1}{|B|}\sum_{i\in B}e_i,\qquad
 \mu=\mu_{[d]},\qquad z_B(x)=\mu+x(\mu_B-\mu).
\]

We first compare the networks of Section~\ref{sec:circuits} with
the original letters at $P$. This will prove the range statement
without encoding the letters or invoking a formula for group codes.

\begin{claim}\label{cl:width}
We have $W_d\le\sqrt{4\pi\ln d}=A_0\sqrt{\log d}$
and $W_d\sim\sqrt{4\pi\ln d}$.
\end{claim}
\begin{proof}
The definition gives $W_d=\sqrt{2\pi}\,\E\max_i G_i$ for
independent standard normal $G_i$. For $u>0$, Jensen's inequality
and the moment generating function of a standard normal give
\[
 \exp\bigl(u\E\max_i G_i\bigr)
 \le \E\exp(u\max_iG_i)\le\sum_{i=1}^d\E\exp(uG_i)=d\exp(u^2/2).
\]
Take natural logarithms, divide by $u$, and set $u=\sqrt{2\ln d}$.
For the reverse asymptotic estimate fix $0<\eps<1$ and put
$t=(1-\eps)\sqrt{2\ln d}$. Integrating the normal density on
$[t,t+1/t]$ gives $d\Pr(G_1>t)\to\infty$. By independence the maximum
exceeds $t$ with probability tending to one. Its negative part is
bounded by $|G_1|$. Divide by $\sqrt{2\ln d}$ and let $\eps\downarrow0$.
\end{proof}

\subsection{The target and its information sets}\label{sec:completion}
Each $r$-set in \eqref{eq:completion} is an information set, since
its symbols identify the word. Temporarily allow an alphabet of
size $Q\ge2$, write $w_*=\log Q$, and let
\[
              Y=\sum_{c\in C}\lambda_c
                        \bigotimes_{i=1}^d\mathbf e_{c_i}.
\]
Here $C$ has unique completion over that alphabet, but we allow
some weights to vanish. Put $N=|\{c:\lambda_c\ne0\}|>0$ and
$\Delta=\log(Q^r/N)$. For a tensor from Lemma~\ref{lem:descent},
$Q=q^n$ and $\Delta\le1$. We want a bound whose leading term is
linear in $w_*$ and whose error from missing words is linear in
$\Delta$.

Put $v_I=r^{-1}\sum_{i\in I}e_i$ and $V=\{v_I:I\in\mathcal I\}$.
For each occurrence $a=(I,i)$ with $i\in I$, define
\[
 V_a(t)=(V\setminus\{v_I\})\cup\{v_I+t(v_I-e_i)\},\qquad
 \mathcal J=\{(I,i):I\in\mathcal I,\ i\in I\}.
\]
The replacement moves one vertex in the direction opposite to
the corresponding terminal. We first record the only analytic
fact about these displacements.

\begin{lemma}[Cancellation of first variations]\label{lem:variation}
For fixed $d$ and $r$,
\[
      \lim_{t\downarrow0}\frac{1}{t}
         \sum_{a\in\mathcal J}\bigl(W(V_a(t))-W(V)\bigr)=0.
\]
\end{lemma}
\begin{proof}
The $v_I$ are distinct, so outside finitely many hyperplanes a vector
$g$ exposes a unique vertex $v_{I_*}$ of $V$. For this fixed $g$ the
strict inequalities between the winning projection and the other
projections persist under all the finitely many displacements for
sufficiently small $t$. Thus when $I\ne I_*$ the support function does
not change. For $I=I_*$ its change is $t\ip{g}{v_{I_*}-e_i}$. Summing
over $i\in I_*$ gives zero by the definition of the centroid.
For every $t>0$, changing just one entry of a maximum changes it by
at most the absolute change in that entry. Hence
\[
       t^{-1}|h_{V_a(t)}(g)-h_V(g)|
                   \le |\ip{g}{v_I-e_i}|.
\]
The sum of the right sides is Gaussian integrable. The exceptional
hyperplanes have measure zero. Dominated convergence proves the limit.
\end{proof}

\begin{lemma}[Price at the information-set centroids]\label{lem:code}
Fix an integer $k\ge r$ and put $t=1/k$. For every ordinary
system of Euclidean prices,
\begin{equation}\label{eq:centroid}
 H_P(Y)\ge w_*\bigl(rW(V)-E_k\bigr) - (1+km)\Delta W(V),
\end{equation}
where $m=|\mathcal J|$ and
$E_k=k\sum_{a\in\mathcal J}\bigl(W(V_a(1/k))-W(V)\bigr)$.
The quantity $E_k$ is independent of $Q$ and tends to zero
for fixed $d$.
\end{lemma}

\begin{proof}
Use the array
\[
 D=\sum_{c\in C}\lambda_c
       \bigotimes_{I\in\mathcal I}\bigotimes_{i\in I}\mathbf e_{c_i}.
\]
The symbols of each word are repeated at the indicated occurrences.
Define two lists indexed by $\mathcal J$,
\[
           x_{I,i}=e_i,\qquad b_{I,i}=v_I .
\]

\emph{The two endpoint placements.}
At $x$, the array is obtained from $Y$ by the local linear maps
sending a basis vector to its repeated tensor power. Therefore
$H(D;x)\le H_P(Y)$. At $b$ every site $v_I$ holds the tuple $c_I$.
By \eqref{eq:completion} it can replace that tuple by the label $c$.
Keep the $N$ labels of nonzero weight. At one site multiply the
vector for each retained $c$ by $\lambda_c^{-1}$. The resulting
diagonal has size $N$. Conversely each retained label can be decoded
at every site and its weight inserted at one site. Thus
\begin{equation}\label{eq:base}
                  H(D;b)=W(V)\log N=(rw_*-\Delta)W(V).
\end{equation}

\emph{Splitting one symbol.}
For $a=(I,i)$, let $b^a$ agree with $b$ except that position $a$
moves to $v_I+t(v_I-e_i)$. We claim
\begin{equation}\label{eq:split}
 H(D;b^a)\le w_*W(V_a(t))+(r-1)w_*W(V).
\end{equation}
Take the product of two independent diagonal tensors. The first
shares a symbol $s\in\Sigma$ on $V_a(t)$. The second shares a tuple
$u\in\Sigma^{I\setminus\{i\}}$ on $V$. At the new point output $s$.
At $v_I$ output the $r-1$ coordinates of $u$. Each other site $v_J$
sees both registers. By \eqref{eq:completion} there is a unique word
with $c_i=s$ and $c_{I\setminus\{i\}}=u$. That site outputs $c_J$.
Choose one such $J\ne I$ to insert the scalar $\lambda_c$, so a
missing word contributes zero. There are at least two $r$-sets.
If sites coincide, perform their operations together at that site.
These instructions on basis vectors extend linearly. Each pair
$(s,u)$ gives exactly one word and conversely. This produces $D[b^a]$
and proves \eqref{eq:split} by \eqref{eq:diagonal}.

\emph{A convex combination.}
At any given occurrence, precisely one of
the $m$ perturbations changes its entry. Because $kt=1$,
\begin{equation}\label{eq:compensate}
                 x+k\sum_{a\in\mathcal J} b^a=(1+km)b
\end{equation}
as lists of vectors. Joint convexity applied to this average gives
\[
      (1+km)H(D;b)\le H(D;x)+k\sum_{a\in\mathcal J} H(D;b^a).
\]
By \eqref{eq:split}, the sum on the right including its factor
$k$ is at most $kmrw_*W(V)+w_* E_k$. Insert \eqref{eq:base}
on the left and cancel $kmrw_*W(V)$. Since $H(D;x)\le H_P(Y)$,
this proves \eqref{eq:centroid}.
The last assertion follows from Lemma~\ref{lem:variation}.
\end{proof}

\begin{corollary}[The ordered Gaussian sum]\label{cor:ordered}
If $G_{(1)}\ge\cdots\ge G_{(d)}$ are the decreasing order statistics
of independent standard normal variables, then
\begin{equation}\label{eq:lower}
             rW(V)=\sqrt{2\pi}\,\E\sum_{j=1}^rG_{(j)} .
\end{equation}
\end{corollary}
\begin{proof}
For each $g$, maximizing $\ip g{v_I}=r^{-1}\sum_{i\in I}g_i$
selects the $r$ largest coordinates. Take expectations.
\end{proof}

Set $a_d=d-rW(V)$. The median estimate
\begin{equation}\label{eq:deficit}
       \frac{\pi}{4}\frac{d}{d+1}\le a_d\le\frac{\pi}{4}
\end{equation}
is proved in Appendix~\ref{app:median}. The upper bound alone
suffices for the lower bounds in this section.

\subsection{The cost of a network sum}
Assign points $y_v$ to the vertices of a network of type $\nu$.
Write
\[
 B_\nu(y)=\sum_i\|e_i-y_{v(i)}\|
    +\sum_e(\log_q s_e)\,W(\{y_v:v\in e\}).
\]
Thus $wB_\nu$ bounds the cost of producing one copy at $P$.
\begin{proposition}\label{prop:joint}
If a weighted table $Y$ satisfying \eqref{eq:completion}, with all
weights nonzero, lies in $\cl(\mathcal N)$, then for any separate
choices of the points for the networks,
\begin{equation}\label{eq:joint}
 1\le\sum_\nu 2^{(w/W_d)(B_\nu-d+a_d)},\qquad
 d-a_d\le\max_\nu B_\nu+\frac{W_d}{w}\log M ,
\end{equation}
where $M$ is the number of networks.
\end{proposition}
\begin{proof}
Fix $k$ in Lemma~\ref{lem:code}. Apply Lemma~\ref{lem:descent}
and use the identity maps in Proposition~\ref{prop:compare}.
With the copies grouped by block, $C^n$ satisfies
\eqref{eq:completion} on an alphabet of size $q^n$. Hence
\[
 nw(d-a_d-E_k)-(1+km)W(V)
 \le H_P(Z_n)\le W_db\log(n+1)+nW_d\log\sum_\nu 2^{w B_\nu/W_d}.
\]
Both bounds use the same price for a given $n$. Divide by $n$
and let $n\to\infty$, then $k\to\infty$. The prime and the
system of prices may vary with $n$. Exponentiation gives the
first inequality, and bounding the sum by $M$ times its maximum
gives the second.
\end{proof}

\subsection{The range obtained from many parts}

\begin{proposition}[Finite bound]\label{prop:many}
In Theorem~\ref{thm:ranges}, let $2\le b\le d$ be an integer.
If $4(1+2\log s)\le\sqrt b\,w$, then
\begin{equation}\label{eq:finite-many}
 \frac{dw}{16b}\le a_dw+ W_d d\log(1+\lfloor d/b\rfloor).
\end{equation}
Consequently, if also $d\ge32b$, then
\begin{equation}\label{eq:threshold}
          w\le 32b\sqrt{4\pi\ln d}\log(1+\lfloor d/b\rfloor).
\end{equation}
\end{proposition}
\begin{proof}
Size zero gives only the zero projected table, a closed set, so
$s\ge1$. For the star in Lemma~\ref{lem:cells}, place the center
at $\mu$ and leaf $U$ at $\mu_U$. The output wires at this leaf
have total length
$\sqrt{|U|(|U|-1)}\le |U|-1/2$, and
$\|\mu_U-\mu\|^2=1/|U|-1/d\le1/b$. The wire to the center
costs at most $\log(s+s^2)/\sqrt b\le w/4$. Each remaining
output costs at most $w$. Hence
\[
             wB_\nu\le (d-|\mathcal U|/4)w
                          \le (d-d/(16b))w .
\]
Use the count in Lemma~\ref{lem:cells} and \eqref{eq:joint}.
For $d\ge32b$ we have $a_d\le\pi/4<1\le d/(32b)$, which
gives \eqref{eq:threshold}.
\end{proof}

\begin{proof}[Proof of the range bound in Theorem~\ref{thm:ranges}]
Put $h=\log_q s$ and $b=\lceil16(1+2h)^2\rceil$. As $w\ge1$,
the wire condition of Proposition~\ref{prop:many} holds.
If $d<32b$, \eqref{eq:range} follows from $b\le65(1+h)^2$.
Otherwise write $x=d/b$. By \eqref{eq:finite-many},
\[
      x\le4\pi+16\eta\log(1+x).
\]
For $y=x/(1+\eta)$ use $1+x\le(1+\eta)(1+y)$ to obtain
$y\le4\pi+16\log(1+\eta)+16\log(1+y)$. Above an absolute
threshold the last term is at most $y/2$. Thus
$x=O(1+\eta\log(2+\eta))$, which proves \eqref{eq:range}.

We give direct choices for the two consequences. Fix $A>0$ and
choose an integer $j\ge32$ with $j>1024A$. For $d\ge64j^2$ put
$b=\lfloor d/j^2\rfloor$. Then $b\ge64$ and
$32b\le d\le2bj^2$. If $h\le\sqrt d/(32j)$, then
$4(1+2h)\le4+\sqrt b/2\le\sqrt b$. By
$\log(1+2j^2)\le8j$ and $\sqrt{4\pi\ln d}\le4\sqrt{\log d}$,
the right side of \eqref{eq:threshold} is at most
$1024d\sqrt{\log d}/j<w$, a contradiction.
For a fixed $B>0$, take an integer $b\ge[4(1+4B)]^2$.
If $s\le(dq)^B\le q^{2B}$, then for $d\ge32b$ the same
proposition gives $w\le256b(\log d)^{3/2}$. This contradicts
$(\log d)^{3/2}=o(w)$.
\end{proof}

\subsection{A bipartition bound and its consequences}\label{sec:two}

The next estimate keeps the constant in the cost of a balanced
cut. We will use it both for the explicit all-degree bound and
for branching programs. Fix $0<x\le1$ and use the points $z_B(x)$
defined at the start of the section.

\begin{lemma}[Cost of one bipartition]\label{lem:two}
Suppose $\rk_U T\le R$ for a nonempty proper set $U$ of size $b$,
where $R\ge1$. If the alphabet size is $Q\ge2$, then
\begin{equation}\label{eq:two}
 H_P(T)\le (\log Q)\left(d-\frac12-x+\frac{x^2}{2}\right)
       +x\sqrt{\frac1b+\frac1{d-b}}\,\log R .
\end{equation}
\end{lemma}
\begin{proof}
We use the two-site construction of~\cite[Lemma~3.2]{Paths} with
both sites chosen from the same simplex. Write $z_B=z_B(x)$ for
$B\in\{U,\overline U\}$. Connect $z_U,z_{\overline U}$ by an
$R$-valued wire. For each $i\in B$,
connect $z_B$ to $e_i$ by a $Q$-valued wire. Write a rank decomposition
$T=\sum_{j=1}^R L_j\otimes R_j$ using zero padding if necessary.
At $z_U$, contract the incident basis labels $(j,(a_i)_{i\in U})$
against the scalar $L_j((a_i)_{i\in U})$. Use $R_j$ on the other side.
After these two local maps, an output entry is exactly the sum over
$j$ in the rank decomposition. This also works at coincident sites,
where a zero-length wire can be prepared locally.

The vectors $\mu_U,\mu_{\overline U}$ are orthogonal, and their
squared lengths are $1/b$ and $1/(d-b)$. Hence the rank wire has
length $x\sqrt{1/b+1/(d-b)}$. For $i\in B$ we have
\[
 \norm{e_i-\mu}^2=1-\frac1d,\qquad
 \ip{e_i-\mu}{\mu_B-\mu}=\norm{\mu_B-\mu}^2=\frac1{|B|}-\frac1d .
\]
Expanding the squared distance gives
\[
 \norm{e_i-z_B}^2
  =1-\frac1d-(2x-x^2)\left(\frac1{|B|}-\frac1d\right).
\]
For $y\in[0,1]$, squaring both sides proves
$\sqrt{1-y}\le 1-y/2$. Here $y=1/d+(2x-x^2)(1/|B|-1/d)$ is
nonnegative and $1-y$ is a squared distance.
As $\sum_{B\in\{U,\overline U\}}|B|(1/|B|-1/d)=1$, the sum of the $d$
delivery lengths is at most $d-1/2-(2x-x^2)/2$.
Each delivery wire costs its length times $\log Q$, proving \eqref{eq:two}.
\end{proof}

\begin{proposition}\label{prop:finite}
Suppose $Y$ satisfies \eqref{eq:completion} with nonzero weights and
lies in the closure of sums of matrices of rank at most $s$ across
the cuts of a nonempty family $\mathcal U$ of balanced sets, one
matrix per cut. With
$\gamma=\max_{U\in\mathcal U}\sqrt{1/|U|+1/(d-|U|)}$ we have
\begin{equation}\label{eq:finite}
 \gamma\log_q s\ \ge\
    1-\frac{x}{2}-\frac{a_d-1/2+W_d\log|\mathcal U|/w}{x}.
\end{equation}
In particular, for the projected closure of general circuits,
$d\ge4$, and $\tau=\sqrt{\pi/2-1}$,
\begin{equation}\label{eq:error}
 \frac{\log_q s}{\sqrt d}\ge
 \frac{\sqrt2}{3}\left(1-\tau-\frac{d\sqrt{4\pi\ln d}}{\tau w}\right).
\end{equation}
\end{proposition}
\begin{proof}
A nonzero target requires $s\ge1$. Apply \eqref{eq:joint} with
one two-vertex network per cut and the wire costs computed in
Lemma~\ref{lem:two}. This gives
\[
 d-a_d\le d-\tfrac12-x+x^2/2+x\gamma\log_q s
                                      +W_d\log|\mathcal U|/w.
\]
Rearrangement proves \eqref{eq:finite}. For circuits, use
Lemma~\ref{lem:balanced}. Since $b(d-b)\ge2d^2/9$ for the allowed
sizes $b$, we have $\gamma\le3/\sqrt{2d}$. Take $x=\tau$,
use $a_d-1/2\le\tau^2/2$, and apply Claim~\ref{cl:width}
and $|\mathcal U|\le2^d$.
\end{proof}

\subsection{Shortening the full polynomial}\label{sec:shortening}
Setting variables to one can make monomials outside the prescribed
coefficient table contribute to the shortened polynomial, so this
step gives no assertion about the projected closure.

\begin{lemma}[Shortening]\label{lem:shorten}
Retain any $k=2t$ blocks with $1\le t\le r$. A substitution by
constants $0,1$ in the other blocks sends $F_{C,\lambda}$ to a
weighted word polynomial with bijective projections on all $t$-sets.
For $\NW_{q,d,\xi}$, a permutation of the remaining labels then
gives $\NW_{q,k,\xi'}$, where $\xi'$ lists the retained points.
\end{lemma}
\begin{proof}
Designate one symbol by $0$, using the field zero for the evaluation
code. Partition the omitted indices into $J$ and $L$ of size $r-t$
each. For $i\in J$ set $X_{i,0}=1$ and all other variables of the
block to zero. This keeps exactly the words with zeros on $J$.
For $i\in L$ set every variable to one, erasing these blocks without
imposing any further condition. For each $t$-set $A$ of retained
indices, $A\cup J$ has size $r$. By \eqref{eq:completion}, every
assignment on $A$ together with zeros on $J$ identifies exactly
one surviving word. Its projected monomial is distinct from all the
others and keeps its nonzero weight.

For the evaluation code the surviving polynomials are exactly
$f=B_J h$, with $B_J(z)=\prod_{i\in J}(z-\xi_i)$ and $\deg h<t$.
This follows by dividing out the distinct prescribed roots.
At a retained index $i$, $B_J(\xi_i)\ne0$. Relabel the variable
with index $a$ by $a/B_J(\xi_i)$. This only permutes labels in
$\F_q$ and sends the monomial of $B_J h$ to that of $h$.
\end{proof}

A substitution of the lemma keeps affine inputs affine. On a full
closure point the same conclusion follows by continuity of the
substitution on all coefficients. In particular the projected table
of the shortened polynomial lies in the projected closure at the
original size.

\begin{proof}[Proof of the finite assertion of Theorem~\ref{thm:all}]
Take $t=\lfloor D_*/96\rfloor$ and $k=2t$. Since $t\ge5$,
$D_*<96(t+1)\le576t/5$, so
\[
           5D_*/288\le k\le D_*/48.
\]
Shorten to $k$ blocks. Here $w\ge2$ and $k\le w$. We use
$3/4\le\tau\le189/250$, $\sqrt2\ge141/100$ and
$\sqrt{4\pi\ln k}\le(74/25)\sqrt{\log w}$, the last following from
$4\pi\ln2<(74/25)^2$. Thus
\[
 \frac{k\sqrt{4\pi\ln k}}{\tau w}\le\frac{37}{450},
 \qquad
 \frac{\sqrt2}{3}\left(1-\tau-\frac{37}{450}\right)\ge\frac{19}{250}.
\]
By \eqref{eq:error},
$\log_q s\ge(19/250)\sqrt k\ge\sqrt{D_*}/100$.
\end{proof}

\subsection{The ordered-program question}\label{sec:abps}

An algebraic branching program (ABP) is a directed acyclic graph with
a source and a sink and affine forms on the edges. It computes the
sum, over source-to-sink paths, of products of the edge labels.
Its size is the number of vertices plus the number of edges.
An ordered set-multilinear ABP has $d$ transitions between successive
layers. Each transition reads homogeneous linear forms in the next
block of a fixed permutation. The width is the largest layer size.
For a sum of $h\ge1$ such programs we allow a different permutation
in every summand and use the total width $\sum_{j=1}^h w_j$, where
$w_j$ is the width of the $j$th program.

\begin{corollary}[Middle cuts]\label{cor:abp}
Under the hypotheses of Theorem~\ref{thm:main}, the number of
vertices (hence also the size) of any ABP computing \eqref{eq:nw}
and the total width of any sum of ordered set-multilinear ABPs
computing it are each at least
\[
                     q^{((1-\sqrt{\pi/2-1})/2-o(1))\sqrt d}.
\]
In particular, for growing even $d=O(\log q/\log\log q)$, a sum
of $d!$ ordered programs of polynomial individual width cannot compute
\eqref{eq:nw}.
\end{corollary}
\begin{proof}
Let $F_v$ be the path polynomial from the source to a vertex $v$.
In topological order it satisfies
\[
      F_v=b_v+\sum_{u<v}F_u L_{uv},
\]
where $b_v$ is one at the source and zero elsewhere, and $L_{uv}$
is the sum of the labels of the edges from $u$ to $v$.
Use the space in \eqref{eq:contexts} with $F_v$ in place of $P_v$,
vertices in place of gates and only sets $U$ of size $r$.
For $|B|\ge r$, the array $A_B(F_v)h(y_{\overline B})$ lies in
this space. When $|B|=r$ this is a generator. When $|B|>r$, expand
each product by \eqref{eq:product}. Since $L_{uv}$ is affine, it can
supply at most one selected variable. Every nonzero term therefore
leaves at least $r$ blocks at $u$. The induction in
Lemma~\ref{lem:balanced} now applies with this threshold.
At the sink, grouping by $U$ gives rank at most the number of
vertices for each middle cut. This implements the middle-cut
argument of~\cite[Lemma~5.2]{Paths} directly on coefficients.

For a sum of ordered programs, cut each program after the first
$r$ blocks of its order. Each path visits exactly one middle vertex
$v$. The sum over paths through $v$ factors as the source-to-$v$
polynomial times the $v$-to-sink polynomial, since every prefix can
be joined to every suffix. These use complementary sets of blocks
and contribute one outer product. There are at most $\sum_j w_j$
middle vertices in all. Grouping by the first-half set $U$ bounds
each rank by that sum. In both models there are at most
$\binom dr\le 2^d$ sets.
For middle cuts $\gamma=2/\sqrt d$. Apply
\eqref{eq:finite} with the number of vertices or the total width
in place of $s$ and set $x=\tau$. Since $\eta=o(1)$, the
claimed exponent follows. The same proof works for weighted
tables with unique completion.

For the question of~\cite[Sections 3.1 and 4]{BDS}, write $L=\log q$.
If $d=O(L/\log L)$ and $d\to\infty$, then $\log d=O(\log L)$ and
$d\sqrt{\log d}=O(L/\sqrt{\log L})=o(L)$. Also
$\log(d!)\le d\log d=O(L)$. Thus $d!$ programs of polynomial
individual width in $dq$ would have polynomial total width in $q$,
contradicting the bound.
\end{proof}

\section{An entropy bound for weighted supports}\label{sec:entropy}

The centroid argument uses the fact that any half of the letters
determine the word. To obtain the leading constant, we will encode
each letter in several indices placed at different points. A subset
of these indices may reveal only partial information about the word.

Let $T$ be a nonzero array over a prime field with finite support
$\Omega\subseteq\prod_{i=1}^m\Sigma_i$. Let $X$ be uniform on
$\Omega$, irrespective of the coefficients. Write $\ent$ and $\mi$
for Shannon entropy and mutual information in bits. Give the indices
positions $x_i$ in a Euclidean space. For a standard Gaussian $G$,
order them by decreasing $u_i=\ip{G}{x_i}$, breaking ties by a
fixed rule, and let $S_i$ be the indices preceding $i$.

For each Gaussian direction, the conditional entropy
$\mathsf{H}(X_i\mid X_{S_i})$ measures how much information index $i$
adds to the prefix. The theorem weights this information by the
height at which it is revealed and averages over directions.
Only the support enters the bound, so it holds for every choice
of nonzero weights on that support.

\begin{theorem}[Support entropy]\label{thm:entropy}
In any ordinary Euclidean system of prices,
\begin{align}
 H(T;x)&\ge\sqrt{2\pi}\,\E_G\sum_i u_i\,\mathsf{H}(X_i\mid X_{S_i})
                                                  \label{eq:entropy}\\
 &=\frac{\sqrt{2\pi}}2\,\E_G\int_{\R}
       \mi(X_{J_t};X_{J_t^c})\,dt,\qquad J_t=\{i:u_i>t\}.
                                                   \label{eq:mutual}
\end{align}
\end{theorem}

For the indicator of an abelian group code, equality
holds~\cite[Theorem A.1]{ATG}. We use this fact for the auxiliary
tensors in Section~\ref{sec:encoding}. For general tensors the
inequality can be strict even for a matrix. An invertible matrix
with full support has positive price at two distinct points, whereas
its row and column indices are independent under the uniform support
distribution. The distribution matters as well. For an all-ones
matrix, sampling uniformly on the diagonal would give positive
mutual information even though the price is zero.

\subsection{The price of copying a common label}

Suppose that, on every nonzero basis entry of a tensor, the same
label in $[D]$ can be read as a function of the local index at each
point of a nonempty set $A$. We can append the label at those points
by basis maps. Appending it at new points has the following cost.
We include the argument to specify how the comparison works over
a small prime field.

\begin{lemma}[Copying a label {\cite[Proposition 5.2]{ETG}}]\label{lem:copy}
If the label is appended at a finite set $B$ as well, the increase
in price is at most
\[
                          (W(A\cup B)-W(A))\log D .
\]
\end{lemma}
\begin{proof}
It suffices to add one point at a time, since the width differences
telescope. We may ignore points already in $A$. Write
$A=\{a_1,\ldots,a_s\}$ and denote the new point by $z$.

First consider a constraint that the sum of $a$ local integer
functions have a specified value. If their ranges have length $O(N)$,
its indicator is a sum of $O_a(N(1+\log N)^a)$ products of local
functions, for $N\ge2$. Shift to nonnegative exponents and extract
the specified coefficient of the product of the corresponding
monomials in one variable. Interpolation takes $O_a(N)$ values.
Over a small field use a finite extension of degree
$O_a(1+\log N)$ large enough for the interpolation. Absorb each
interpolation weight into one factor, expand the factors in a
basis of the extension, and apply a ground-field linear functional
taking $1$ to $1$. This gives the stated count over the ground field.
Such a sum of products can be implemented by a diagonal, shared
only among the $a$ points, whose size is the number of products.
The local maps multiply by the corresponding functions and erase
the summation index.

In particular, if the sum of the local functions is nonnegative
on the current support, restricting to total weight zero cannot
increase the price. On $b$ copies the single constraint on the sum
over all copies selects exactly the required tensor power, since no
copy has negative weight. The local ranges now have length $O(b)$
for the fixed tensor. The diagonal costs $O(\log(b+1))$ by
\eqref{eq:diagonal}. Divide by $b$ and let $b\to\infty$.
This argument applies when the selected tensor is nonzero, and
otherwise the assertion is immediate.

Use labels $0,\ldots,D-1$ and denote the old label by $h$.
Introduce a freely summed register $v_j$ at $a_j$ and a register
$g$ at $z$, each in the same range. These local all-ones vectors
cost zero. First impose
\[
                   g=h+\sum_{j=2}^s v_j-(s-1)v_1 .
\]
The interpolation bound uses a diagonal on $A\cup\{z\}$ of size
at most $O_s(D(1+\log D)^{s+1})$ for $D\ge2$.
On this support $(g-h)^2$ is a sum of local integer functions.
Indeed, substitute the displayed expression for $g$ in $-2gh$.
Each old point knows $h$. Restrict to total weight zero, so $g=h$.
Now the local weight
\[
      \sum_{j=2}^s v_j^2-(s-1)v_1^2
                       =\sum_{j=2}^s(v_j-v_1)^2
\]
is nonnegative, by the first constraint with $g=h$. Restricting
again to zero leaves the desired copy and an independent diagonal
of size $D$ on $A$. This description includes $s=1$. The diagonal
returns $W(A)\log D$ in the price comparison.

Finally apply the entire construction to $k$ copies of the input,
regarding their label string as one label of size $D^k$. The two
zero-weight restrictions apply separately at each fixed $k$.
After division by $k$ the cost of the first constraint tends to
$W(A\cup\{z\})\log D$. Subtract the returned cost to obtain the
claim. The case $D=1$ is immediate.
\end{proof}

\subsection{Decoding along finitely many orders}

\begin{proof}[Proof of Theorem~\ref{thm:entropy}]
If all positions coincide, the price is zero and the chain rule
reduces the ordered sum to $u_1\mathsf{H}(X)$, whose expectation
is zero. Every threshold cut is then trivial.

Otherwise, let $Z$ be the Minkowski sum of the segments
$[-x_i,x_i]$ and the symmetric segments generated by all nonzero
differences $x_i-x_j$. Write $V$ for its vertices,
$h_Z(g)=\max_{v\in V}\ip gv$, and $\Gamma_v$ for the directions
exposing $v$ uniquely. Then $h_Z(g)\ge\max_i|\ip g{x_i}|$.
The order of the projections is fixed in each $\Gamma_v$. Indeed,
a direction orthogonal to a nonzero difference exposes a face
containing a translate of its segment. The open normal cone at a
vertex is convex, so the signs of the comparisons cannot change
there. Identical positions use the fixed tie rule. The cones cover
all but a Gaussian null set. Denote the conditional entropies for
the order at $v$ by $a_{vi}$. In particular
\begin{equation}\label{eq:chainentropy}
                    \sum_i a_{vi}=\log|\Omega|.
\end{equation}

\emph{Local messages.}
Take $n$ independent words from $\Omega$. Fix $\eps>0$.
For each $v$ and $i$ the sender at $i$ can encode its own string
using at most $\lceil2^{n(a_{vi}+2\eps)}\rceil$ messages so that
decoding in the order at $v$ succeeds simultaneously for all $v$
on all but $o(|\Omega|^n)$ strings of words. We give the binning
argument~\cite{SW}. Assign the possible strings at $i$ independently
and uniformly to the message bins. Given the true preceding
strings, look for a unique string in the received bin of conditional
probability at least $2^{-n(a_{vi}+\eps)}$. The probability that the
true string fails the cutoff tends to zero by the law of large
numbers for its conditional self-information. There are at most
$2^{n(a_{vi}+\eps)}$ candidates. Conditional on the words, the
probability that any other candidate shares the bin is at most
$2^{-n\eps}$. A union bound over the first decoding error at each
vertex and the fixed finite set of vertices proves the assertion
for some deterministic choice of all encoders.

\emph{An exact diagonal.}
Call a string bad if some decoder fails or gives a wrong answer.
Each vertex outputs the decoded label, or the zero vector on
failure. At each vertex also delete every label output there by
any bad string. Thus all bad strings are killed. Since every good
string outputs its own distinct label at every vertex, at most
$|V|$ times the number of bad strings are lost among the good ones.
Restrict all vertices to the common surviving labels. For large $n$
at least $|\Omega|^n/2$ labels survive. Their coefficients are
nonzero products, which can be normalized at a single vertex.
All these instructions are maps on local basis vectors, extended
linearly. The resulting diagonal is exact.

\emph{Transporting the messages.}
Copy each original index in the basis once for each $v\in V$.
For $t>0$, place the copy indexed by $(i,v)$ at $x_i+tv$.
The price of this copied array is at most
\begin{equation}\label{eq:sumpositions}
                  nH(T;x)+tnW(V)\log|\Omega|.
\end{equation}
At the positions $x_i$ the copying is local and reversible on
its image. At positions $tv$ each vertex holds the entire word
string, giving a diagonal of size $|\Omega|^n$. To justify
\eqref{eq:sumpositions}, express $x_i+tv$ as the convex combination
of $\ell x_i/(\ell-1)$ and $\ell tv$ with weights $1-1/\ell$
and $1/\ell$. Use joint convexity, the diagonal formula at the
second list, and \eqref{eq:transport} at the first list as
$\ell\to\infty$. No homogeneity of $H$ on a general tensor is needed.

Every point of $x_i+tV$ holds the $i$th string and can therefore
compute each message encoded from it. By Lemma~\ref{lem:copy}, delivering the message for $v$
to $(t+1)v$ costs at most $n(a_{vi}+2\eps)+1$ times
\[
 D_{vi}(t)=W((x_i+tV)\cup\{(t+1)v\})-W(x_i+tV).
\]
Keep the original indices until all messages have been delivered.
Then erase them by the all-ones functionals and apply the decoders
above. Comparing the resulting diagonal with \eqref{eq:sumpositions}
gives
\begin{align*}
 (t+1)W(V)(n\log|\Omega|-1)
 &\le nH(T;x)+tnW(V)\log|\Omega|\\
 &\quad+\sum_{v,i}\big(n(a_{vi}+2\eps)+1\big)D_{vi}(t).
\end{align*}
Divide by $n$, take $n\to\infty$ at fixed $t,\eps$, and then take
$\eps\downarrow0$.

\emph{Letting $t$ tend to infinity.}
The integrand for $D_{vi}(t)$, apart from the factor $\sqrt{2\pi}$, is
\[
             \Pos{t(\ip Gv-h_Z(G))+\ip G{v-x_i}} .
\]
Almost surely it tends to
$\ind_{\Gamma_v}(G)(h_Z(G)-u_i)$ and is bounded by
$|\ip G{v-x_i}|$. Dominated convergence and \eqref{eq:chainentropy}
cancel the terms containing $h_Z$ and give \eqref{eq:entropy}.
For the equality in \eqref{eq:mutual}, summation by parts gives
\[
 \sum_i u_i\mathsf{H}(X_i\mid X_{S_i})=
 \min_i u_i\,\mathsf{H}(X)+
       \int_{\min_i u_i}^{\max_i u_i}\mathsf{H}(X_{J_t})\,dt .
\]
Average this identity for $G$ and $-G$. The two endpoint terms
sum to minus the range times $\mathsf{H}(X)$, and the two sets in the
integrals are complementary after reversing the threshold, except
at finitely many values. This proves the formula.
\end{proof}

\section{Encoding letters by the order of Gaussian projections}\label{sec:encoding}

The simplex comparison loses $a_dw$ against the reference cost
$dw$ at the origin. We will choose a linear map on each letter so
that, at the origin, the cost of the maps alone matches the lower
bound for the transformed target. The maps can have very large
output spaces. They act on both sides of a tensor comparison,
and we never ask the circuit to compute the encoded polynomial.

\subsection{Which shares determine a letter?}

Identify $\Sigma$ with a cyclic group of order $q$. At block $i$
take a subgroup
\[
                   K_i\subseteq\Sigma\times\Sigma^{J_i}
\]
projecting onto its first coordinate. The first coordinate is the
input letter and the others are its shares. Given a letter, sample
the shares uniformly in its fiber. Require that all the shares
together determine the letter, and that for each $A\subseteq J_i$
either its shares determine the letter or their joint distribution
is independent of the letter. In the first case call $A$ qualified.
We take $q\ge2$.

Any monotone formula in AND and OR gives such an encoding by the
construction of Benaloh and Leichter~\cite{BL}. Give each leaf its
own coordinate. An OR gate sends its letter to every child.
An AND gate samples a uniform tuple of child letters whose sum is
the parent letter. Make the random choices in distinct subtrees
independently conditional on their inputs. All constraints are
group equations, and every internal value can be recovered from
the leaves below it. Every consistent choice for a fixed root has
the same probability, so the root and leaves form the required
subgroup with uniform conditional fibers.

At an OR gate, any qualified child suffices. If no child qualifies,
conditional independence and independence of each observation from
its input give independence from the parent letter. At an AND gate
one can recover the parent if all children qualify. If one child
fails to qualify, the letters at all other children are independent
and uniform given any parent letter, and the observations in the
remaining child are independent of its own letter. This proves the
dichotomy by induction.

Place share $j$ at $x_{ij}\in\R^d$ and let $W_{\rm out}$ be the
width of the whole output set. For fixed $G$, read the shares in
decreasing order of $\ip G{x_{ij}}$. Write $h_i=h_i(G)$ for the
height at which the prefix in block $i$ first qualifies. OR takes
the maximum of its children's heights and AND takes their minimum.
Thus any expression in maxima and minima of finitely many linear
projections can serve as $h_i$. Repeated leaves at one point are
allowed. Ties do not affect the height.

\subsection{Comparing the cost of the encodings}

The linear map $U_i$ sends the basis vector of a letter to the sum
of the basis vectors of all share tuples in its fiber. Including
the input index, the coefficient array of $U_i$ is the indicator
tensor of $K_i$. To price the factors of $U=\bigotimes_i U_i$, we
use the following formula.

\begin{theorem}[Gaussian cut formula {\cite[Theorem A.1]{ATG}}]\label{thm:group}
In an ordinary spectral system on a whole Euclidean flat, for the
indicator tensor of a subgroup of a product of finite abelian groups,
the price equals the right side of \eqref{eq:entropy} under the
uniform distribution on the subgroup.
\end{theorem}

In the cut formulation of the cited theorem the integrand is the
logarithm of the flattening rank. For a subgroup $K$ and a cut
$J\mid J^c$, the nonempty row supports are cosets of the subgroup
of second components paired with zero. Equal cosets give equal
rows and distinct cosets give independent rows over any field.
Their number is $|\pi_J K|\,|\pi_{J^c}K|/|K|$. Both marginal
distributions are uniform on their images, so the logarithm is
precisely the mutual information. This explains the equivalence
with the order formulation by \eqref{eq:mutual}.

For real numbers $(h_i)$ let $\Top_r(h)$ denote the sum of their
$r$ largest entries. If the input at block $i$ is supplied at $z_i$,
put
\begin{equation}\label{eq:gain}
 \mathcal G(z)=\sqrt{2\pi}\,\E\left[
        \Top_r(h)-\sum_i\max\{h_i,\ip G{z_i}\}\right].
\end{equation}
For a network with vertex positions $y_v$ write $z_i=y_{v(i)}$ and
\[
           L_\nu(y)=\sum_e(\log_q s_e)\,W(\{y_v:v\in e\}).
\]

\begin{proposition}[Encoded comparison]\label{prop:encoded}
Under the hypotheses of Proposition~\ref{prop:joint}, for any of
the above encodings with $W_{\rm out}>0$ and separate choices of
vertex positions for each network,
\begin{equation}\label{eq:encoded}
          1\le\sum_\nu
             2^{(w/W_{\rm out})(L_\nu(y^\nu)-\mathcal G(z^\nu))}.
\end{equation}
\end{proposition}
\begin{proof}
For a fixed input letter the entropy of the shares on $A\subseteq J_i$
is $w b_i(A)$, independent of the letter because the fibers are
translates. Let $\mathcal B_i$ be the Gaussian ordered sum for
$b_i$, that is, $\sqrt{2\pi}$ times the expectation of the sum of
each share's projection times the increment of $b_i$ at that share.
For the uniform distribution on $K_i$, the normalized entropy of
any prefix is $b_i(A)$ plus one if the input has appeared or the
shares in $A$ qualify, and just $b_i(A)$ otherwise. Thus by
Theorem~\ref{thm:group} the array of $U_i$ with input at $z_i$ costs
\begin{equation}\label{eq:encodecost}
          w\left[\mathcal B_i+
            \sqrt{2\pi}\,\E\max\{h_i,\ip G{z_i}\}\right].
\end{equation}
The sum of these costs plus $wL_\nu$ is an upper bound for one
transformed network. This is where the upper direction of the
group code formula is needed.

For the complete target, every output tuple comes from at most
one word since the full shares determine all letters. Hence no
coefficient cancels. A uniform output can be sampled by choosing
a uniform word of $C$ and then independent uniform points in the
associated fibers. For a set of shares with parts $A_i$, let $J$
be the blocks that qualify. The conditional entropy given the word
is $w\sum_i b_i(A_i)$. The additional information about the word
is precisely the entropy of its letters on $J$. These letters
can be recovered, and the remaining observations give no further
information once they are known. By \eqref{eq:completion} this
additional entropy is $w\min\{|J|,r\}$. In the projection order
the first $r$ qualifications therefore contribute $w\Top_r(h)$.
Theorem~\ref{thm:entropy} gives the lower bound
\begin{equation}\label{eq:encodedtarget}
      w\left[\sum_i\mathcal B_i+\sqrt{2\pi}\,\E\Top_r(h)\right].
\end{equation}

We need this bound after the transfer of Lemma~\ref{lem:descent}.
Every marginal of the complete output distribution is uniform on
its support. In fact, for prescribed feasible observations, the
qualified letters are fixed and have a constant number
$q^{r-\min(|J|,r)}$ of completions. At every block the projection
of a conditional fiber has constant multiplicities on its image.
The image for an unqualified block is independent of the input.
These facts give the asserted uniformity, also for $n$ copies.

Deleting at most half of the input strings deletes at most half
of the output strings, since all fibers have the same size.
Each prefix probability under the surviving uniform distribution
is at most twice its complete value. Its entropy is therefore at
least the complete prefix entropy minus one bit. By summation by
parts in \eqref{eq:entropy}, the total loss on proper prefixes is
at most $\sqrt{2\pi}$ times the expected range, or $2W_{\rm out}$.
The terminal entropy cannot increase, and its coefficient has
nonpositive expectation since it is the least projection. Thus
$H(U_n Z_n;x)$ is at least $n$ times \eqref{eq:encodedtarget}
minus $2W_{\rm out}$. Here all the maps have zero-one matrices
over the field of the comparison.

Apply \eqref{eq:master} with the upper costs from \eqref{eq:encodecost}.
Divide by $n$ and let $n\to\infty$ at fixed $d,q$ and fixed encodings.
Both the loss of two widths and the logarithmic term disappear.
The common quantity $w\sum_i\mathcal B_i$ cancels. Moving
the remaining target term inside the exponential gives
\eqref{eq:encoded}.
\end{proof}

\subsection{A median as the recovery threshold}\label{sec:med}

Let $M_i$ be the median of the $d-1$ coordinates other than $G_i$.
First set
\[
                            h_i=G_i-M_i .
\]
This is the median of the $d-1$ projections on $e_i-e_j$, $j\ne i$.
The $r$th largest is the maximum, over all $r$-sets, of the minimum
on the set. Hence the preceding formula construction realizes these
heights with $W_{\rm out}=2W_d$. Almost surely $h_i>0$ holds exactly
when $G_i$ is among the largest $r$ coordinates. Consequently
$\Top_r(h)=\sum_i\max(h_i,0)$ and $\mathcal G(0)=0$.
The full target attains the upper bound obtained by supplying all
letters at one point and contracting the input tensor there.

We next estimate the saving when we move the inputs. Write
$E_i=\{G_i>M_i\}$ and $a=(d-a_d)/(d-1)$. Then
\begin{equation}\label{eq:gradient}
           \sqrt{2\pi}\,\E[G\ind_{E_i}]=a(e_i-\mu).
\end{equation}
By symmetry and \eqref{eq:lower}, the $i$th coordinate on the
left is $(d-a_d)/d$ and all other coordinates are equal. Their
sum, including the $i$th coordinate, is zero because the sample
mean is independent of the centered coordinates determining $E_i$.

\begin{lemma}\label{lem:move}
Suppose $z_i\perp\mu$ and $\|z_i\|<1$. For the median encoding,
\begin{equation}\label{eq:move}
 \mathcal G(z)\ge a\sum_i\ip{e_i-\mu}{z_i}
                  -\sum_i\frac{\|z_i\|^2}{2(1-\|z_i\|)} .
\end{equation}
\end{lemma}
\begin{proof}
We allow $h_i=G_i-M_i+A_i$ with $A_i$ a square-integrable function
of the other coordinates. Set $u_i=\ip G{z_i}$,
$b_i=\ip{e_i}{z_i}$ and $R_i=u_i-b_iG_i$.
A lower bound on $\Top_r(h)$ is obtained by choosing the $r$
indices with $E_i$ true. Compare $\max(h_i,u_i)$ with
$h_i\ind_{E_i}+u_i\ind_{E_i^c}$. The expected linear term in the
difference in \eqref{eq:gain} is given by \eqref{eq:gradient}, since
$\E u_i=0$. It remains to bound the cost of choosing the wrong side.

Condition on the coordinates other than $G_i$. For $v=G_i-M_i$,
\[
                h_i-u_i=(1-b_i)v-C_i,\qquad
                C_i=R_i+b_iM_i-A_i .
\]
The wrong side can be chosen only between $0$ and $C_i/(1-b_i)$.
There the absolute difference is linear, with height $|C_i|$
at zero. Integrate the resulting triangle using the density bound
$1/\sqrt{2\pi}$. This gives the more general inequality
\begin{equation}\label{eq:rawmove}
 \mathcal G(z)\ge a\sum_i\ip{e_i-\mu}{z_i}
                   -\sum_i\frac{\E C_i^2}{2(1-b_i)}.
\end{equation}
For $j\ne i$ we have $\E G_j M_i=1/(d-1)$. Indeed, average over
$j\ne i$ and use independence of the sample mean and the centered
sample, together with translation equivariance of the median.
Also $\E M_i^2\le1$. The ratio of the median density to the
standard normal density is a constant times
$[\Phi(t)(1-\Phi(t))]^{r-1}$, with $\Phi$ the standard normal
distribution function. It decreases for $t>0$, so by symmetry
and normalization the absolute median has no larger tails than
the absolute standard normal. Since the coordinates of $z_i$
sum to zero,
\[
 \E(R_i+b_iM_i)^2=
  \|z_i\|^2-b_i^2-\frac{2b_i^2}{d-1}+b_i^2\E M_i^2
     \le\|z_i\|^2 .
\]
Take $A_i=0$ in \eqref{eq:rawmove} and use $b_i\le\|z_i\|$.
\end{proof}

\subsection{Reducing the width of the output set}\label{sec:trim}

The difference vectors $e_i-e_j$ allow the largest and the smallest
Gaussian coordinates to contribute simultaneously to the width.
We keep the same first-order saving while reducing this width
by averaging the central order statistics.

Let $\ell=2u+1$ be the largest odd integer at most $d/(\ln d)^2$,
for sufficiently large $d$. Write $G^{(i)}_{(j)}$ for the
\emph{increasing} order statistics of the coordinates other than
$G_i$, and set
\[
         \overline M_i=\frac1\ell\sum_{j=-u}^u G^{(i)}_{(r+j)},
                    \qquad h_i=G_i-\overline M_i .
\]
To obtain $\overline M_i$, choose $r+u$ of the other coordinates,
average the largest $\ell$ chosen values, and minimize this average
over the choices. The minimum is attained by choosing the smallest
$r+u$ coordinates, by monotonicity of each order statistic.
The inner average is a maximum over $\ell$-subsets. Thus $h_i$
is a maximum of minima of projections on the points
\[
           e_i-\frac1\ell\sum_{j\in J} e_j,
                  \qquad |J|=\ell,\quad i\notin J .
\]

\begin{lemma}\label{lem:trim}
These positions satisfy $W_{\rm out}\le(1+o(1))W_d$ and
$\E(\overline M_i-M_i)^2=o(1/d)$. For every fixed $C_0>0$,
uniformly when $z_i\perp\mu$ and $\max_i\|z_i\|\le C_0/\sqrt d$,
\begin{equation}\label{eq:trim}
 \mathcal G(z)\ge\sum_i\ip{e_i-\mu}{z_i}
                    -\tfrac12\sum_i\|z_i\|^2-o(1).
\end{equation}
\end{lemma}
\begin{proof}
The negative average of any $\ell$ coordinates is at most
$t+\ell^{-1}\sum_j(-G_j-t)_+$ for $t\ge0$, where $x_+=\max(x,0)$.
Take $t=\sqrt{2\ln(d/\ell)}$ and use
$\E(-G_j-t)_+\le\varphi(t)$ for the standard normal density $\varphi$.
The excess over $W_d$ is at most $O(1+\sqrt{\ln(d/\ell)})=o(W_d)$
by Claim~\ref{cl:width}.

Fix $i$ and suppress its superscript. Put
$U_j=\Phi(G_{(j)})$, $s_j=j/d$ and $f=\Phi^{-1}$. The $d$ spacings
of the uniform order statistics, including the two end spacings,
are uniform on the simplex of sum one. This follows from the
constant joint density on the ordered region and the unit Jacobian
of the change of variables. The sum of any $b$ spacings has density
proportional to $x^{b-1}(1-x)^{d-b-1}$ for $0<b<d$, by integrating
over the two simplices of sums $x$ and $1-x$. Integrating the
first two moments gives
\[
 \E U_j=s_j,\qquad \Var U_j=\frac{j(d-j)}{d^2(d+1)},\qquad
 \Var(U_j-U_r)=\frac{|j-r|(d-|j-r|)}{d^2(d+1)}.
\]
With probability $1-\exp(-\Omega(d/(\ln d)^2))$, the central
$\ell$ order statistics $U_j$ all lie within $1/\ln d$ of $1/2$.
Indeed, for each endpoint $t=1/2\pm1/\ln d$, count the samples
among the $d-1$ independent uniform variables that are at most $t$.
If a central order statistic lies outside the interval, one of
these counts differs from its mean by $\Omega(d/\ln d)$. Applying
the Azuma--Hoeffding inequality~\cite{Azuma} to the partial sums
of the centered indicators for each count gives the stated bound.
On this interval $f'$ differs uniformly from $f'(1/2)$ by $o(1)$.
Thus for $|j-r|\le u$,
\[
 f(U_j)=f(s_j)+f'(1/2)(U_j-s_j)+R_j,\qquad
                  \E R_j^2=o(1/d)
\]
uniformly. On the indicated event this follows from the mean value
theorem and the variance of $U_j$. On the complement use
Cauchy--Schwarz and $\E\max_j|G_j|^4\le3d$.

By symmetry the central average of $f(s_j)$ is zero.
Subtract the expansion at $j=r$ from the average of the central
$\ell$ expansions. Each centered spacing difference has variance
at most $\ell/d^2=o(1/d)$, so convexity of the square gives the
claimed mean square error.

Finally take $A_i=M_i-\overline M_i$ in \eqref{eq:rawmove}.
The proof of Lemma~\ref{lem:move} gives $\sum_i\E(R_i+b_iM_i)^2\le\sum_i\|z_i\|^2=O(1)$,
where $R_i$ now has the meaning in \eqref{eq:rawmove}.
Since $\sum_i\E A_i^2=o(1)$, Cauchy--Schwarz bounds the sum of the
cross terms by $o(1)$. We may replace all denominators by two at
cost $o(1)$. Also $a=1+O(1/d)$ and the linear sum is $O(\sqrt d)$.
This proves \eqref{eq:trim}.
\end{proof}

\section{The leading constants}\label{sec:sharp}

With the median encoding, exactly $r$ letters are recoverable
above height zero. They form an information set, so at the origin
the target bound matches the cost of supplying the encoded letters.
The deficit $a_d w$ of the simplex comparison has disappeared.
Averaging the central order statistics preserves this match up to
the $o(1)$ error in \eqref{eq:trim}.

It remains to compare the first-order saving in \eqref{eq:trim}
with the cost of sharing the gate index. For a fixed partition,
that cost depends on the three sites only through their width.
At unit width the best linear saving depends on the three part
sizes. Its minimum over the allowed partitions is $1/2$, which
gives the leading coefficient once we control the quadratic term
and the cost of summing over partitions.

\subsection{Three sites at unit width}

For a partition as in Lemma~\ref{lem:triple}, let $p_j=|B_j|/d$ and
\[
       f_j=\frac1{\sqrt d}\sum_{i\in B_j}(e_i-\mu),
                     \qquad j=1,2,3 .
\]
Then $\sum_j f_j=0$, $\|f_j\|^2=p_j(1-p_j)$, and
$\ip{f_i}{f_j}=-p_ip_j$ for $i\ne j$.

\begin{lemma}[Three-site optimization]\label{lem:three}
For $0\le p_j\le1/2$ of sum one, the maximum of
$\sum_j\ip{f_j}{y_j}$ over triples of width one is
\[
                  A(p)=\sqrt{\prod_{j=1}^3(1-p_j)}\ge1/2.
\]
A maximizing triple in $\mu^\perp$ can be chosen with
$\sum_jp_j y_j=0$, $\max_j\|y_j\|\le1$, and
\[
                   V(p):=\sum_j p_j\|y_j\|^2\le1/4.
\]
When all $p_j$ are positive we may take $\|y_i-y_j\|=p_i+p_j$
for $i\ne j$.
\end{lemma}
\begin{proof}
We use the circumcircle construction of
\cite[Lemmas VII.18.3--4]{Clique}. When the $p_j$ are positive,
the successive oriented sides $f_1,f_2,f_3$ form an acute triangle
by the inner products above. Its area is $\sqrt{p_1p_2p_3}/2$,
by the Gram determinant of two sides. If $R$ is its circumradius,
the side lengths and area give $2R=A(p)$. Write
$f_j=R(u_j-u_{j-1})$, where the $u_j$ are the unit vectors from
the circumcenter to the vertices and the indices are cyclic.
For any triple of width one,
\[
 \sum_j\ip{f_j}{y_j}=R\sum_j\ip{u_j}{y_j-y_{j+1}}
               \le R\sum_j\|y_j-y_{j+1}\|=2R .
\]
The circumcenter lies inside the triangle. Positive coefficients
$l_j$ with $\sum l_j=2$ and $\sum l_j u_j=0$ therefore exist.
Set $y_j-y_{j+1}=l_j u_j$ and translate to weighted mean zero.
The construction stays in the span of the $f_j$ and gives equality.

To compute the lengths, the coefficient of $u_j$ in the positive
relation is proportional to the area of the parallelogram spanned
by the other two unit vectors. This area is $\sin(2\theta_j)$,
where $\theta_j$ is the interior angle at $u_j$ in the inscribed
triangle. Using the area and adjacent sides gives
\[
 \sin(2\theta_j)=
 \frac{2\sqrt{p_1p_2p_3}}{(1-p_j)(1-p_{j+1})}.
\]
Thus $l_j$ is proportional to $1-p_{j+2}$, and normalization gives
$l_j=p_j+p_{j+1}$. The minimum of $\sum_j\ln(1-p_j)$ on the
truncated simplex is attained at a vertex by concavity. The vertices
are permutations of $(1/2,1/2,0)$, giving $A(p)\ge1/2$.

For any centered triple of width one we have
\[
              \sum_j p_j\|y_j\|^2
                  =\sum_{i<j}p_ip_j\|y_i-y_j\|^2.
\]
The three lengths are in $[0,1]$ and sum to two. By convexity the
right side is bounded by its largest value at a permutation of
$(1,1,0)$, at most $\max_i p_i(1-p_i)\le1/4$.
Centering and the diameter bound give $\|y_j\|\le1$.
If one proportion vanishes, the other two are $1/2$. Place their
points at distance one along the direction of the first nonzero
$f_j$, symmetrically about zero, with the unused point at zero.
The difference of the two nonzero terms is bounded by the diameter
times $\|f_j\|=1/2$ and this choice attains the bound.
\end{proof}

\subsection{The coefficient one half}

\begin{proposition}\label{prop:half}
In the model of Theorem~\ref{thm:ranges}, put $c=(\log_q s)/\sqrt d$.
For $d\ge4$ and $0<t<\sqrt d$,
\begin{equation}\label{eq:finitehalf}
              c\ge\frac{d-a_d}{2(d-1)}
                   -\frac{t}{8(1-t/\sqrt d)}
                   -\frac{2\eta\log 3}{t}.
\end{equation}
When $\eta=O(1)$, we have
\begin{equation}\label{eq:half}
                   c\ge\frac12-\sqrt{\eta\log 3/2}-o(1).
\end{equation}
\end{proposition}
\begin{proof}
For each partition use the triple of Lemma~\ref{lem:three}, with
$z_i=t y_j/\sqrt d$ for $i\in B_j$. We have
\begin{equation}\label{eq:scaled}
 \sum_i\ip{e_i-\mu}{z_i}=t A(p),\qquad
 \sum_i\|z_i\|^2=t^2 V(p),\qquad L_\nu=tc.
\end{equation}
The last equality uses the single shared label in \eqref{eq:triple}.
There are at most $3^d$ networks. Applying \eqref{eq:encoded}
to the median encoding, with $W_{\rm out}=2W_d$, gives
$\min_\nu(\mathcal G(z^\nu)-L_\nu)\le2\eta\log3$.
Substitute \eqref{eq:move} and \eqref{eq:scaled} to obtain
\eqref{eq:finitehalf}.

Now replace the median by the central average of
Lemma~\ref{lem:trim}. The output width is at most $(1+o(1))W_d$,
and the same triples satisfy \eqref{eq:scaled}. Combining
\eqref{eq:encoded} with \eqref{eq:trim} gives, uniformly for
$0\le t\le2$,
\[
            t(1/2-c)-t^2/8\le\eta\log3+o(1).
\]
Here the width error contributes $o(1)$ because $\eta$ is bounded.
Since $c\ge0$, the maximum on the left is $2(1/2-c)_+^2$ and
is attained in the stated interval. This proves \eqref{eq:half}.
\end{proof}

\begin{proof}[Proof of Theorem~\ref{thm:main} and the leading term in
Theorem~\ref{thm:ranges}]
By Claim~\ref{cl:width}, $d\sqrt{\log d}=o(w)$ implies $\eta=o(1)$.
Apply \eqref{eq:half}. The only hypothesis on the words used in
the comparison is \eqref{eq:completion}, and a circuit matching
the specified coefficients puts the target in the projected closure.
\end{proof}

\subsection{Merging two parts before summation}

Shortening requires a lower bound at a fixed positive $\eta$.
In this regime the cost of summing over partitions affects the
leading coefficient. We can reduce that cost by grouping terms
of the circuit decomposition before applying \eqref{eq:encoded}.

\begin{theorem}\label{thm:merge}
For $\eta=O(1)$ in Theorem~\ref{thm:ranges},
\begin{equation}\label{eq:merge}
 \frac{\log_q s}{\sqrt d}\ge
 \min\left\{\frac{2\sqrt5}{9}(1-\sqrt{2\eta})_+,\ 
       \frac{10\sqrt2}{27}-\sqrt{\frac{272}{729}\eta\log3}\right\}
       -o(1).
\end{equation}
In particular, $\limsup\eta\le1/8$ gives a coefficient of at least
$\sqrt5/9-o(1)$.
\end{theorem}
\begin{proof}
When one part contains nearly half the blocks, merging the
other two changes the linear saving very little and reduces the
number of terms we must count. For more evenly sized parts, keeping
all three sites gives a larger linear saving and a smaller quadratic
penalty than the uniform estimates in Proposition~\ref{prop:half}.
We use separate bounds for the two classes.

If the largest part has size at least $4d/9$, retain it, breaking
ties by the order of the triple. Group terms by the position of the
retained part in the triple and its set of blocks.
Lemma~\ref{lem:triple} bounds the rank of each group across the
retained part by $s$, even when the retained factor is $D_{v,B_3}$.
There are at most $3\cdot2^d$ groups. Keep all remaining partitions
as triples. The resulting list of networks is independent of the
circuit, and its sums contain all projected circuit outputs. Thus
\eqref{eq:encoded} applies to the projected closure.

Let $p$ denote the proportion of the retained part $B$ and
$\sigma=\sqrt{p(1-p)}$. For a two-site configuration of distance
one and weighted mean zero, take the first point to be
$(1-p)u$ and the other $-pu$, with $u$ the unit vector along
$d^{-1/2}\sum_{i\in B}(e_i-\mu)$. The analogues of $A(p)$ and
$V(p)$ in \eqref{eq:scaled} are $\sigma$ and $\sigma^2$.
Consequently the saving $\mathcal G-L_\nu$ after scaling is at least
\[
               t(\sigma-c)-t^2\sigma^2/2-o(1),
                       \qquad c=(\log_q s)/\sqrt d .
\]
Its optimized lower bound is $\tfrac12(1-c/\sigma)_+^2-o(1)$.
Here $\sigma\ge2\sqrt5/9$ and the optimizing $t$ is uniformly
bounded. If these groups contribute at least half the sum on the
right of \eqref{eq:encoded}, their count gives
\[
        \tfrac12(1-9c/(2\sqrt5))_+^2
          \le (W_{\rm out}/w)\log(6\cdot2^d)+o(1)=\eta+o(1).
\]

For every remaining triple, $1/9\le p_i\le4/9$.
By Lemma~\ref{lem:three},
\[
 A(p)\ge\frac{10\sqrt2}{27},\qquad
 V(p)=\sum_{i<j}p_i p_j(p_i+p_j)^2
     =\sum_{i<j}p_i p_j-5p_1p_2p_3\le\frac{136}{729}.
\]
For the first inequality minimize the concave logarithm as before,
now at permutations of $(4,4,1)/9$. For the last put $m=\min p_i$.
If $m\le1/5$, the coefficient of the product of the other two
proportions is $1-5m\ge0$, so
\[
 V(p)\le m(1-m)+(1-5m)(1-m)^2/4 .
\]
This decreases on $[1/9,1/5]$ and equals $136/729$ at $1/9$.
If $m\ge1/5$, then $\sum_{i<j}p_i p_j\le1/3$, and the product
on $1/5\le p_i\le1/2$ is at least $(1/5)(3/10)(1/2)$ by
concavity of its logarithm. This suffices as well.

The saving for these triples is at least
$t(10\sqrt2/27-c)-t^2(136/729)/2-o(1)$ for bounded $t$.
Optimize this quadratic on $t\ge0$. If the triples contribute
at least half the sum, their count of at most $3^d$ gives
\[
           (10\sqrt2/27-c)_+^2
                  \le(272/729)\eta\log3+o(1).
\]
At least one class contributes half, which proves \eqref{eq:merge}.
At $\eta=1/8$ the first bound is $\sqrt5/9$, and the second is
greater than $1/4$ using $\log3<8/5$.
\end{proof}

\begin{proof}[Proof of the asymptotic assertion of Theorem~\ref{thm:all}]
Let $\ell$ be the largest even integer at most
$\min\{d,w/(8A_0\sqrt{\log w})\}$. Then $\ell\to\infty$,
$\ell\ge(1/(8A_0)-o(1))D_*$ and $\ell\le w$ for large $d$.
By Claim~\ref{cl:width}, $\ell W_\ell/w\le1/8$.
Shorten the full polynomial by Lemma~\ref{lem:shorten} and apply
Theorem~\ref{thm:merge} in length $\ell$. We obtain
\[
        \log_q s\ge(\sqrt5/9-o(1))\sqrt\ell
                           \ge(c_*-o(1))\sqrt{D_*}.
\]
\end{proof}

The asymptotic conclusion also holds if one keeps the entire
homogeneous component of degree $d$ before taking the closure.
To see this, compute the components of degrees $0,\ldots,d$
simultaneously at each gate, using truncated convolution at a
product gate. This gives the required component as the full output
of a circuit of size $O((s+1)(d+1)^2)$. The map on coefficient
vectors is linear, so the same inclusion holds after taking closures.
The overhead contributes only $O(\log d)=o(w\sqrt{D_*})$ to
the logarithm of the size, so the asymptotic constant is unchanged.

\section{Limitations and open questions}\label{sec:limits}

Three features of the argument bear on the remaining range.
First, ranks across whole blocks can be large simultaneously even
for a small circuit. Second, optimizing the positions for each cut
has an intrinsic first-order limit. Third, the circuit expansion
imposes substantial cancellation between different partitions.
The last observation uses the exact support, which the price of a
sum in \eqref{eq:weightedadd} does not record.

\subsection{What the ordinary cut ranks determine}\label{sec:rank}

We consider only the tuple of ordinary flattening ranks indexed by
bipartitions of whole variable blocks. For the full-rank method with partitions
of individual variables, see
Raz and Yehudayoff~\cite[Section~4]{RY}.
The following example shows why the block ranks alone cannot
certify our lower bound over an infinite field.

\begin{proposition}[A determinant with the same cut ranks]\label{prop:control}
Over every infinite field, there is a set-multilinear polynomial $F$
on the same blocks as \eqref{eq:nw} with
\[
       \rk_U A(F)=\rk_U A(\NW_{q,d,\xi})
              =q^{\min\{|U|,d-|U|\}}\quad (U\subseteq[d]).
\]
A single choice of weights works for all $U$. The polynomial has a
circuit of size $O(d^2q+d^4)$ and a general algebraic branching program
of size $O(d^4q)$. These division-free size bounds hold in every
characteristic for any fixed choice of weights.
\end{proposition}
\begin{proof}
By transposing if necessary, take $|U|\le r$. Every assignment on $U$
extends to an evaluation word by \eqref{eq:completion}, and the
complement determines the word. Distinct rows of the NW flattening
therefore have disjoint nonempty supports. This gives the stated rank.

\emph{One polynomial for all cuts.}
Fix disjoint halves $L,R$ of the blocks. Order each half and form
the $r$-by-$r$ matrix
\[
 M_{ij}=z_{ij}\sum_{a\in\F_q} X_{i,a}X_{j,a}
             \qquad (i\in L,\ j\in R).
\]
Let $F_z=\det M$. Each permutation uses each block once. Extend $U$
to any $r$-set $A$. There is a perfect matching between $L$ and $R$
that also crosses $A\mid\overline A$ on every edge. Indeed,
$|L\cap A|=|R\setminus A|$ and $|R\cap A|=|L\setminus A|$.
Pair the corresponding sets by any two bijections.

Set just the parameters on this matching to one and the rest to
zero. The determinant becomes the product of the matched inner products
up to a common sign. Vary the partners of $U$ freely as column indices,
and fix both ends of every other edge to the same symbol. This yields
an identity submatrix of order $q^{|U|}$ up to that sign. Thus for
each cut one maximum-size minor is a nonzero polynomial in the parameters,
including in characteristic two. The product of these minors is
nonzero because the parameter ring is an integral domain. Over an
infinite field one can specialize the product to a nonzero value.
Indeed, specialize all but one parameter inductively to preserve
a nonzero coefficient in the last one, then avoid its finitely
many roots. This is the only use of infinitude.

\emph{Division-free computation.}
We combine the determinant recursion of
Berkowitz~\cite{Berkowitz}
with the closed walks of
Mahajan and Vinay~\cite{MV}.
Work modulo $t^{r+1}$ over $\F[X]$. For a trailing
principal submatrix $B$ of $M$ write
\[
 B=\begin{pmatrix}a&u^\top\\ v&C\end{pmatrix},\qquad
 \det(I+tB)=\det(I+tC)\left(1+ta-t^2u^\top
                  \sum_{j=0}^{r-2}(-tC)^j v\right).
\]
Indeed $(I+tC)^{-1}=\sum_{j=0}^r(-tC)^j$ in this ring. Subtract
$tu^\top(I+tC)^{-1}$ times the lower rows from the first row of
$I+tB$. Its right part vanishes. In the first entry the terms with
$j\ge r-1$ vanish modulo $t^{r+1}$. Iterate down to the empty matrix,
whose determinant is one. The coefficient of $t^r$ is $\det M$.

Identify rows and columns with $[r]$ by their chosen orders. Each
factor at stage $i$ contributes either one or a walk from $i$ back
to $i$ with all internal vertices greater than $i$.
A walk of length $\ell$ contributes the product of its matrix entries
with sign $(-1)^{\ell-1}$ and power $t^\ell$. A branching program
stores the stage, the current vertex and the total length so far.
It can skip the stage with weight one, or take a first edge from $i$
with its matrix entry as weight. Further edges use the negated entry.
A return to $i$ ends the stage. Each edge of a walk increments the
length, and a skip advances the stage, so the program is acyclic.
Accept only total length $r$ after the final stage.

The stage, vertex and length each have $O(r)$ possibilities, and
each state has $O(r)$ possible next steps. Thus there are $O(r^3)$
states and $O(r^4)$ transitions. Replace an edge with matrix entry
$\pm M_{ij}$ by $q$ parallel two-edge paths with affine labels
$\pm z_{ij}X_{i,a}$ and $X_{j,a}$. This gives size $O(d^4q)$.
A circuit computes the $r^2$ entries once in $O(r^2q)$ gates and
reuses them in the path recurrence with $O(r^4)$ further gates.
Only addition, subtraction and multiplication are used.
\end{proof}

\subsection{A limit on savings from moving two sites}

Consider any of the letter encodings of Section~\ref{sec:encoding}.
Suppose a comparison includes every middle cut, charges a common
index of size $s$ across it and bounds the target price by the cost
of supplying all its inputs at one point. We show that some cut
cannot save more than $d/(2\sqrt{d-1})$ times the distance between
the two sites, in units of $w$, before paying for its common index.
This gives a limiting coefficient $1/2$ for such a comparison.

Indeed, the normalized cost function for input $i$ is
\[
                 F_i(z)=\mathcal B_i+
                       \sqrt{2\pi}\,\E\max\{h_i,\ip Gz\}.
\]
It is convex and $1$-Lipschitz, since an increase in the maximum
is bounded by the positive part of the increment of the linear
projection and $\sqrt{2\pi}\,\E(\ip Gu)_+=\|u\|$.
Also $F_i(z)-\|z\|$ is bounded by a constant in absolute value,
by comparison with $h_i=0$. Thus $\sum_i F_i$ has a minimizer $z_0$.
By the subgradient sum rule for finite convex functions on Euclidean
space, there are $-v_i\in\partial F_i(z_0)$ with $\sum_i v_i=0$,
and $\|v_i\|\le1$. For a uniform $r$-set $A$,
\[
 \E\left\|\sum_{i\in A}v_i\right\|^2
       =\frac{d}{4(d-1)}\sum_i\|v_i\|^2\le\frac{d^2}{4(d-1)} .
\]
This follows by expanding the square and using the inclusion
probabilities $r/d$ and $r(r-1)/(d(d-1))$.
Choose $A$ at or below the average. By the supporting inequalities
at $z_0$, moving the two groups to $y,y'$ saves at most
$\ip{\sum_{i\in A}v_i}{y-y'}$. A wire of cost
$(\log_q s)\|y-y'\|$ absorbs this saving as soon as
$\log_q s\ge d/(2\sqrt{d-1})$. The same restriction applies to a
comparison containing all triples of sizes $(r,r,0)$, since the
third site can be placed on the segment and the width is at least
the distance between the first two sites. This is a restriction on
the particular estimate with a common rank bound on every cut.

\subsection{Cancellation between partitions}\label{sec:cancel}

Here we ask what a small circuit matching the table would have to
do outside $C$. We first add all contributions with the same ordered
partition, as in \eqref{eq:triple}, allowing arbitrary cancellations
in this step. The following count concerns the resulting arrays.

\begin{proposition}\label{prop:cancel}
Suppose $Y=\sum_{\nu=1}^M Y_\nu$ is supported exactly on a set
$C$ satisfying \eqref{eq:completion}. Each $Y_\nu$ may use a
different three-part partition with all parts of size at most $r$.
Assume its rank across each part versus the rest is at most $s$.
Then
\[
 \sum_\nu|\spt Y_\nu|\ge\frac{q^d}{(Ms)^2},\qquad
 \left|\left(\bigcup_\nu\spt Y_\nu\right)\setminus C\right|
                   \ge\frac{q^d}{M^3s^2}-q^r .
\]
In particular, if a circuit of size $s=q^{o(d)}$ matches the
projected table, then at least $q^{d-o(d)}$ positions outside $C$
have nonzero contributions from two or more distinct partitions
in Lemma~\ref{lem:triple}.
\end{proposition}
\begin{proof}
For a subspace $V$ of functions on a finite set define
$m_V(x)=\min\{|\spt v|:v\in V,\ v(x)\ne0\}$, taking the minimum
of the empty set to be infinity. We have
\[
                       \sum_x 1/m_V(x)\le\dim V .
\]
In increasing order of support size extend a basis of the span
of the functions considered so far, using actual functions of
the current size. The first basis vector nonzero at $x$ has
support size $m_V(x)$, since those up to any size span all
functions of at most that size. Each basis vector accounts for
a total contribution of at most one.

Write $T=Y_\nu$, with parts $B_1,B_2,B_3$ of sizes $b_i$.
Let $V_i$ be the space spanned by functions on $B_i$ obtained by
fixing the other two groups. Write $N_3(z)$ for the number of
nonzero entries at third index $z$. For each $a\in\spt T$,
\[
        N_3(a_{B_3})\ge m_{V_1}(a_{B_1})\,m_{V_2}(a_{B_2}).
\]
Indeed, change the first group while retaining a nonzero entry,
and for each resulting choice change the second group. Each step
has at least the indicated number of choices at the original
value of that group. With $K_\nu=|C\cap\spt T|$, take cube roots,
sum over the hits and apply H\"older's inequality to obtain
\[
 K_\nu^3\le
 \left(\sum_{a\in C}N_3(a_{B_3})\right)
 \prod_{i=1}^2\sum_{a\in C}\frac{1}{m_{V_i}(a_{B_i})}
 \le q^{3r-d}|\spt T|s^2 .
\]
The last step uses $\dim V_i\le s$ and the fact that each assignment
to $B_i$ occurs $q^{r-b_i}$ times in $C$. Empty parts cause no
change. Now $\sum_\nu K_\nu\ge q^r$, so
$\sum_\nu K_\nu^3\ge q^{3r}/M^2$. This proves the first bound.
Divide by $M$ and subtract $q^r$ to get the second.
In \eqref{eq:triple} we have $M\le3^d=q^{o(d)}$ since $q\ge d$.
An entry outside $C$ cannot have just one nonzero contribution.
\end{proof}

The exponent $d-o(d)$ concerns the logarithm of the number of
positions. The proportion of the ambient table need not tend to
one. The proposition requires an actual decomposition, which a
limit point need not have with the same parameters.

\subsection{The remaining range}

Does $q^{\Omega(\sqrt d)}$ hold uniformly for every growing even
$d\le q$? For $d=q=2^m$, Theorem~\ref{thm:all} gives
\[
         \log\size_\F(\NW_{q,d,\xi})
            \ge (c_*-o(1))\,m^{3/2}/(\log m)^{1/4},
\]
whereas the target is $\Omega(m2^{m/2})$ on the same logarithmic scale.

The median encoding removes the deficit at the origin, but summing
over partitions still costs up to $W_{\rm out}d\log3$. Even after
identifying complementary middle cuts, specifying a cut takes
$\log(\binom dr/2)=d-O(\log d)$ bits. Can the dependence among
terms that share gates, together with the cancellations required by
Proposition~\ref{prop:cancel}, reduce this cost?

Enlarging the alphabet poses a different difficulty. At points in
$\F_q$, expanding the coefficients in a basis of $\F_{q^n}$ over
$\F_q$ gives $n$ independently evaluated polynomials. Uniqueness
of the basis expansion identifies the larger evaluation table with
the regrouped $n$th power of the original table. Yet a circuit for
the larger polynomial must accept an independent variable for each
tuple in each block. Multiplying disjoint copies supplies only
products of individual variables. Lemma~\ref{lem:descent} transfers
coefficient arrays without providing such a circuit conversion.

\appendix
\section{The Gaussian deficit}\label{app:median}

For completeness we establish the estimate \eqref{eq:deficit}
used in the simplex and median comparisons.
\begin{lemma}[Median estimate]\label{lem:median}
For every even $d\ge2$,
\[
      \frac{\pi}{4}\,\frac{d}{d+1}\ \le\ a_d\ \le\ \frac{\pi}{4}.
\]
\end{lemma}
\begin{proof}
Let $Z$ be the median of $G_2,\ldots,G_d$. Apart from ties, $G_1$
is among the largest $r$ entries if and only if $G_1>Z$. With
$\varphi,\Phi$ the standard normal density and distribution function,
independence gives
\[
   \E[G_1\ind_{\{G_1>Z\}}\mid Z]
                 =\int_Z^\infty u\varphi(u)\,du=\varphi(Z).
\]
The last equality follows from $\varphi'(u)=-u\varphi(u)$.
Sum over the $d$ coordinates and use \eqref{eq:lower} to get
\begin{equation}\label{eq:median}
         a_d=d\,\E h(Z),\qquad h(z)=1-e^{-z^2/2}.
\end{equation}

Write $c=\sqrt{2/\pi}$ and $u(z)=2\Phi(z)-1$, so
$u'(z)=c e^{-z^2/2}$. We need two elementary estimates.
First,
\begin{equation}\label{eq:sandwich}
        \frac{u(z)^2}{2c^2}\ \le\ h(z)\ \le\ \frac{z u(z)}{2c}.
\end{equation}
All three functions are even. For $z\ge0$, the left inequality
follows by integrating $u(s)u'(s)/c^2\le s e^{-s^2/2}$ from zero
to $z$, since $u(s)\le cs$. For the right inequality, pair $s$
with $z-s$ in the integral of $(s-z/2)e^{-s^2/2}$. For
$0\le s\le z/2$ the paired integrand is
$(s-z/2)(e^{-s^2/2}-e^{-(z-s)^2/2})\le0$. Thus
$\int_0^z s e^{-s^2/2}\,ds\le (z/2)\int_0^z e^{-s^2/2}\,ds$.

Second, for independent standard normal $X_1,X_2$, the disk of radius
$|z|$ is contained in the square $[-|z|,|z|]^2$. Polar integration
gives
\[
       1-e^{-z^2/2}=\Pr(X_1^2+X_2^2\le z^2)
                  \le \Pr\left(\max_i|X_i|\le |z|\right)=u(z)^2 .
\]
Equivalently,
\begin{equation}\label{eq:disk}
                   1-u(z)^2\le e^{-z^2/2}=u'(z)/c.
\end{equation}

Since the $2r-1$ transformed variables $u(G_2),\ldots,u(G_d)$ are
independent and uniform on $(-1,1)$, the median $U=u(Z)$ has density
$C_r(1-v^2)^{r-1}$ there. For a direct derivation put $p=(1+v)/2$. The event $U\le v$
requires at least $r$ successes among $2r-1$ independent trials of
probability $p$. Differentiating its probability with respect to $v$
gives
\[
  \frac12\frac{d}{dp}\sum_{j=r}^{2r-1}\binom{2r-1}{j}
       p^j(1-p)^{2r-1-j}
  =\frac{2r-1}{2}\binom{2r-2}{r-1}p^{r-1}(1-p)^{r-1}.
\]
Indeed $j\binom{n}{j}=n\binom{n-1}{j-1}$ and
$(n-j)\binom{n}{j}=n\binom{n-1}{j}$ cancel all the interior terms.
This yields the density with
$C_r^{-1}=\int_{-1}^1(1-v^2)^{r-1}\,dv$.
Integrating the derivative of $v(1-v^2)^r$ gives
$1-(2r+1)\E U^2=0$. The lower bound in \eqref{eq:deficit}
now follows from \eqref{eq:median} and \eqref{eq:sandwich}.

For the upper bound use the density
$C_r(1-u(z)^2)^{r-1}u'(z)$ of $Z$. Since $d=2r$, integration by
parts gives
\begin{align*}
 d\,\E[Z u(Z)]
    &=-C_r\int_{\R} z\,\frac{d}{dz}(1-u(z)^2)^r\,dz\\
    &= C_r\int_{\R}(1-u(z)^2)^r\,dz\\
    &\le \frac{C_r}{c}\int_{\R}(1-u(z)^2)^{r-1}u'(z)\,dz
      =\frac1c .
\end{align*}
The boundary term vanishes by \eqref{eq:disk}, which also gives
the inequality. By the right side of \eqref{eq:sandwich},
$a_d\le 1/(2c^2)=\pi/4$.
\end{proof}

\section{A finite bound by splitting each letter into bits}\label{app:split}

We can derive a finite bound from Theorem~\ref{thm:entropy}
without using the upper bound for group codes. Here each block
maps a letter to a single tuple of bits. We state separately the
support inequality that enters the formalization.

\begin{proposition}\label{prop:split}
Let $d\ge4$, let $\beta=1/(2\sqrt2)$, and suppose that
$Y\in\cl(\cA_s)$ has nonzero weights and unique completion.
For any $\epsilon>0$ satisfying
\begin{equation}\label{eq:splitthreshold}
       4d\le\epsilon w,\qquad
       160d\sqrt{\log d}<\epsilon^2w ,
\end{equation}
we have $s\ge q^{(\beta-\epsilon)\sqrt d}$.
\end{proposition}

\subsection{A price test for an antipodal list}

Suppose $m=dk$ unit vectors $x_j$ come in opposite pairs, counting
multiplicities. Let $W_x$ be their width, $u_j=\ip G{x_j}$ and
$M=\max_j u_j=-\min_j u_j$. For a proper nonempty subset $S$ of
the indices define
\[
 \gamma_S=\sqrt{2\pi}\,\E
       \Pos{\min_{j\in S}u_j-\max_{j\notin S}u_j}.
\]
Set the weights of the empty and full sets to zero. For a finite
nonempty support $\Omega$, let $\kappa_S(\Omega)$ be the probability
that two independent uniform members agree on $S$.

\begin{corollary}\label{cor:score}
For every prime-field tensor $T$ supported exactly on $\Omega$,
with arbitrary nonzero entries there, and every ordinary system,
\begin{equation}\label{eq:score}
 H(T;x)\ge -W_x\log|\Omega|-\sum_S\gamma_S\log\kappa_S(\Omega).
\end{equation}
\end{corollary}
\begin{proof}
The positive gaps in a direction are the successive differences
after sorting by projection. By summation by parts in
\eqref{eq:entropy}, the last projection contributes
$-M\log|\Omega|$ and the other terms are gaps times prefix
entropies. For a distribution $(p_i)$, concavity of the logarithm
gives $\sum_i p_i\log p_i\le\log\sum_i p_i^2$.
Apply this to each prefix and average.
\end{proof}

With $a(S)=\min\{|S|,m/2\}$ we have
\begin{equation}\label{eq:ideal}
       \sum_S\gamma_S=2W_x,\qquad
       \sum_S\gamma_S a(S)=m+\tfrac m2 W_x .
\end{equation}
The first identity sums the gaps. In the second, subtracting
$m M/2$ from the sum of the gaps times $a(S)$ in each direction
gives the sum of the largest $m/2$ projections. By antipodality
this is $\sum_j |u_j|/2$, with normalized expectation $m$.
Ties contribute zero gaps.

\subsection{Choosing the injections before taking powers}

Fix $k\ge w$ integral and $\Delta=k-w$. Independently at each
block choose a uniform injection from $\Sigma$ to $\{0,1\}^k$.
For a mask $S$ of $j$ bits, let $s_i$ be the number read at
block $i$. Write $\kappa_S$ for the collision probability of
the resulting one-copy support. We claim that
\begin{equation}\label{eq:collision}
       \E_{\rm inj}\kappa_S
           \le q^{-r}+2^{d\Delta-j}\le 2^{1+d\Delta-a(S)} .
\end{equation}
For different letters in block $i$, after selecting the first image
the second is uniform among the remaining $2^k-1$ possibilities.
Their probability of agreement on the selected bits is
$\rho_i=(2^{k-s_i}-1)/(2^k-1)$. For two independent uniform words
$c,c'$ the expected collision probability is therefore the average of
\[
        \prod_i(\rho_i+(1-\rho_i)\ind_{\{c_i=c'_i\}}).
\]
Expand according to the set $I$ of selected equalities. Their
simultaneous probability is $q^{-\min(|I|,r)}$ by unique
completion. The expansion weights sum to one. Bound this
probability by $q^{-|I|}+q^{-r}$ and use
\[
 \prod_i\left(\rho_i+\frac{1-\rho_i}{q}\right)
  \le 2^{d\Delta}\prod_i\left(\rho_i+\frac{1-\rho_i}{2^k}\right)
  =2^{d\Delta-j}.
\]
This proves \eqref{eq:collision}, since $q^{-r}=2^{-rk+r\Delta}$.

By Jensen's inequality fix a \emph{single} choice of injections
such that
\[
   \sum_S\gamma_S(a(S)+\log\kappa_S)
                         \le (1+d\Delta)\sum_S\gamma_S .
\]
Repeat them in each copy. For every $n$, retaining at least half
of $C^n$ gives a support $\Omega_n$ after the injections, with
$\kappa_S(\Omega_n)\le4\kappa_S^n$. Indeed each ordered pair of
survivors has probability at most four times its original probability.
Corresponding bits in different copies are grouped. Thus
\begin{equation}\label{eq:loss}
 \mathcal L_n:=\sum_S\gamma_S(na(S)+\log\kappa_S(\Omega_n))
                 \le 2W_x[n(1+d\Delta)+2].
\end{equation}
Since $\log|\Omega_n|\le nrw\le nm/2$, equations
\eqref{eq:score} and \eqref{eq:ideal} imply
\begin{equation}\label{eq:splitlower}
                         H(T_n;x)+\mathcal L_n\ge ndk
\end{equation}
for every array supported exactly on $\Omega_n$.
The injections need only be good for the weighted sum. They need
not meet a separate upper bound for every mask.

\subsection{Positions and the cost of a partition}

Write $\lceil w/2\rceil=dR+B$ with $0\le B<d$ and set
$k=2(dR+B)$, so $w\le k<w+2$. At block $i$ use $R$ rounds.
In each round put two copies of $(e_i-e_j)/\sqrt2$ for each
$j\ne i$ and one pair $\pm e_i$ for $j=i$. Add $B$ more pairs
$\pm e_i$. The whole list $(x_{i\ell})$ is antipodal.
For a fixed coordinate $i_0$ each projection is bounded above by
$\max_iG_i+\max_i(-G_i)+|G_{i_0}|$, hence
\begin{equation}\label{eq:pairwidth}
                  W_x\le2W_d+2\le10\sqrt{\log d}.
\end{equation}

For a partition in Lemma~\ref{lem:triple} let
$F_a=\ind_{B_a}-p_a\ind_{[d]}=\sqrt d f_a$ and
$S_0=\sum_a p_a(1-p_a)\in[1/2,1]$. Put $z_a=tF_a/d$ with $t\ge0$.
We use the estimates
\begin{equation}\label{eq:light}
        \|F_a\|^2\le d/4,\qquad W(\{z_1,z_2,z_3\})
                                     \le 2t S_0/\sqrt d .
\end{equation}
Indeed, $\|F_a\|^2=dp_a(1-p_a)$ and for $x=p_a,y=p_b$, $a\ne b$,
\[
      2\|F_a-F_b\|/\sqrt d
           =2\sqrt{x+y-(x-y)^2}\le1+4xy/(x+y).
\]
The squared difference of the two sides of the inequality, in the
order right square minus left square, times $(x+y)^2$ is
$(2(x+y)^2-(x+y)-4xy)^2$. The denominator is positive since
$x+y\ge1/2$. To sum over the three pairs, let $x,y,z$ be the three
proportions and $A,D$ the elementary symmetric functions of
degrees two and three in $1-2x,1-2y,1-2z$. Substitution of
$z=1-x-y$ gives
\[
 8(x+y)(y+z)(z+x)
 \left(8S_0-3-4\sum_{\rm cyc}\frac{xy}{x+y}\right)
     =A+2A^2+(5+4A)D\ge0 .
\]
Taking the semiperimeter proves \eqref{eq:light}.

Write $a(i)$ for the part containing $i$. Summing in each round gives
\begin{align*}
 \sum_\ell x_{i\ell}&=\frac{2R}{\sqrt2}
                    \left(de_i-\sum_j e_j\right),\\
 \frac1{kd}\sum_{i,\ell}\ip{x_{i\ell}}{F_{a(i)}}
       &=\frac{dR}{dR+B}\,2\beta S_0
                              \ge 2\beta S_0-\frac{2d}{w}.
\end{align*}
For the inequality use $B<d$, $2\beta S_0\le1$ and $k\ge w$.

\begin{proof}[Proof of Proposition~\ref{prop:split}]
Suppose the bound fails. Then $s\ge1$ and
$c=\log s/(k\sqrt d)<\beta-\epsilon$.
At the site of each part produce its split letters locally and send
one bit to each prescribed output. For a unit vector $x$ use
$\|x-z\|\le1-\ip xz+\|z\|^2/2$, which follows from
$(\|x-z\|-1)^2\ge0$. Adding the cost of the common gate index
by \eqref{eq:light} bounds the price per network by
\[
 k\left[d-t(2\beta S_0-2d/w)+t^2/8+2tS_0c\right]
       \le k\left[d-t(\beta-c-2d/w)+t^2/8\right].
\]
With $t=2\epsilon$ this is at most $k(d-\epsilon^2/2)$ by
\eqref{eq:splitthreshold}.

Fix the injections chosen above and apply Lemma~\ref{lem:descent}
and Proposition~\ref{prop:compare} to the triple expansion.
Equivalently, the injections may be applied before transfer, since
they just relabel basis vectors and pad with zeros. The resulting
$T_n$ has a support of the form $\Omega_n$. Using $\Delta<2$,
$\log3<2$ and $d\ge4$ gives, for a fixed finite constant $E$,
\[
 H(T_n;x)+\mathcal L_n\le
 nkd-nk\epsilon^2/2+8nW_xd+E\log(n+1)+4W_x .
\]
By \eqref{eq:pairwidth} and \eqref{eq:splitthreshold},
$8W_xd\le80d\sqrt{\log d}<w\epsilon^2/2$.
For all sufficiently large $n$ we have a strict violation of
\eqref{eq:splitlower}, hence of \eqref{eq:score}. This contradicts
Corollary~\ref{cor:score}.
\end{proof}

\section{A finite estimate using a tree of products}\label{app:tree}

We give a second explicit bound for shortening. It uses only the
simplex comparison. In this argument it is useful to keep track
of adjacency between parts of a product, even though this increases
the number of networks.

\begin{proposition}\label{prop:tree}
Let $\ell$ be divisible by $20$, $\ell\ge2048$, and
$\ell W_\ell/w\le0.355$. In length $\ell$, under the projected
closure hypothesis of Theorem~\ref{thm:ranges},
\[
                           \log_q s>\sqrt\ell/10 .
\]
For the full closure in length $d$ this holds for every such
$\ell\le d$. In particular one may take
$\ell=20\lfloor3D_*/500\rfloor$ whenever this is at least $2048$,
giving an asymptotic lower bound of
$(\sqrt3/50-o(1))\sqrt{D_*}$ on $\log_q s$ without the group code
formula.
\end{proposition}

\subsection{A quadratic bound for the delivery cost}

For a tree on $j$ vertices with vertex loads $p_i>0$ equal to the
fractions of the $\ell$ blocks attached there, write
$P_0=\operatorname{diag}(p_i)$. Let $L$ be its graph Laplacian
with positive weights $\lambda_e$, so
$x^\top Lx=\sum_{e=ab}\lambda_e(x_a-x_b)^2$. Write $h_e=\log_q s_e$.
There are positions in the simplex for which the cost in
Proposition~\ref{prop:joint} satisfies
\begin{equation}\label{eq:trace}
 B_\nu\le \ell-\frac12\operatorname{tr}((P_0+L)^{-1}P_0)
                         +\frac1{2\ell}\sum_e h_e^2/\lambda_e.
\end{equation}
Indeed, let $U_{ai}=\ind_{\{v(i)=a\}}/\ell$ and let $Z$ have the
vertex positions as rows. Then $UU^\top=P_0/\ell$.
For delivery to a unit point use
$\|e_i-z\|\le1-\ip{e_i}z+\|z\|^2/2$, and on each internal edge use
$h_e t\le\ell\lambda_e t^2/2+h_e^2/(2\ell\lambda_e)$.
The resulting upper bound is
\[
 \ell-\ell\operatorname{tr}(U^\top Z)
  +\tfrac{\ell}{2}\operatorname{tr}(Z^\top(P_0+L)Z)
  +\tfrac1{2\ell}\sum_e h_e^2/\lambda_e .
\]
Choose $Z=(P_0+L)^{-1}U$ to get \eqref{eq:trace}.
The matrix is positive definite. A solution to $(P_0+L)y=b$
with $b\ge0$ cannot have a negative minimum, by the row equation
there. Thus $Z\ge0$. Since $U\ind=(P_0+L)\ind$, its row sums
are one.

For the unweighted Laplacian $L_G$ of a tree, set
$D=\operatorname{diag}(u_i)$ with $u_i>0$, $M=\sum_i u_i$,
$A=D+xL_G$ with $x>0$, and $T=\operatorname{tr}(A^{-1}D)$.
Then
\begin{equation}\label{eq:treeinverse}
           T[\,M+x(j-2)+xT\,]\ge\left(\sum_i\sqrt{u_i}\right)^2 .
\end{equation}
To see this put $g_i=(A^{-1})_{ii}$ and $a_i=A_{ii}=u_i+x\deg i$.
Deleting $i$ separates its neighbors. The Schur complement at $i$
gives $1/g_i\le a_i-x^2\sum_{h\sim i}1/a_h$, since the inverse of
the remaining principal submatrix has diagonal entries at least
the reciprocals of its diagonal entries, again by Schur complements.
Therefore
\[
 \sum_i1/g_i\le M+2x(j-1)-x^2\sum_h\frac{\deg h}{a_h}
      = M+x(j-2)+x\sum_h u_h/a_h\le M+x(j-2)+xT.
\]
Cauchy--Schwarz applied to $\sum_i\sqrt{u_i g_i}\sqrt{1/g_i}$
proves \eqref{eq:treeinverse}.

\subsection{Cutting a parse tree}

\begin{proof}[Proof of Proposition~\ref{prop:tree}]
Expand a circuit into ordered parse trees, choosing one signed
branch at a sum or difference, both branches at a product, and
one term at an affine input. Occurrences of a repeated predecessor
are expanded independently. Keep the trees using each block exactly
once. We partition each tree by its variable leaves. For a related
partition by numbers of nodes see~\cite[Proposition VII.17.3]{Clique}.

Set $b=\ell/20$. Starting from the leaves, accumulate the number
of variable leaves still attached. As soon as this reaches $b$,
remove the connected piece and return count zero to the parent.
Each piece has between $b$ and $2b-2$ variables, since each
child returns fewer than $b$. Its top node is an operation gate.
A virtual root collects the remainder, which may be empty and
has fewer than $b$ variables. Contracting pieces gives an ordered
rooted tree with $j$ edges, where
$jb\le\ell\le j(2b-2)+b-1$, so $10\le j\le20$.

Label each cut edge by the top gate of the piece below it. For a
fixed tree shape, assignment of blocks and list of labels, sum
locally over all trees with holes at the cut edges. In order from
left to right, each hole must have the prescribed predecessor
and returns load zero. Check the cutting rule internally and at
the top, with the original output prescribed at the virtual root.
These choices glue independently and uniquely. Hence multiplication
of the local sums and contraction of the gate indices gives the
required network. Merge the root with its first child, summing
over their common gate label. For fixed sets at the other pieces,
the distribution of the remaining blocks between these two pieces
can be summed inside the merged table. No other table uses that
distribution. The resulting tree has $j$ vertices and edge sizes
at most $s$. There are at most $4^j j^\ell$ choices, since the
original ordered tree is encoded by its $2j$ down and up steps.

Take $u_i=20p_i$. All $u_i$ lie in $[1,2]$ except possibly the
merged load in $[1,3]$, and their sum is $20$. Chord bounds for
the square root on $[1,2]$ and $[2,3]$ give
\[
             \sum_i\sqrt{u_i}\ge j+0.414(20-j)-0.097
                                      =0.586j+8.183.
\]
Indeed, $1+0.414(u-1)\le\sqrt u$ on $[1,2]$ and the excess is
at most $0.097$ on $[2,3]$, by checking endpoints.
Choose $\lambda_e=9/200$ throughout \eqref{eq:trace}.
Multiplying both matrices by $20$ identifies the trace there
with $T$ in \eqref{eq:treeinverse} for $x=9/10$.
It follows that $T>0.29j+3.14$. At this proposed value of $T$
the lower bound for the right side of \eqref{eq:treeinverse}
minus the left side is
\[
                  0.006706j^2-0.152604j+0.939849>0
\]
by its negative discriminant, and the left side increases with $T$.

Suppose $\log_q s\le\sqrt\ell/10$. Each
$h_e^2/(\ell\lambda_e)$ is at most $2/9$. For $10\le j\le20$,
\begin{equation}\label{eq:eleven}
 0.29j+3.14-\frac{11}{7}-\frac{2(j-1)}9
     >\frac{71}{100}\left(\log j+\frac{2j+4}{2048}\right).
\end{equation}
For an integer certificate, take in order
\[
 3322,\ 3460,\ 3585,\ 3701,\ 3808,\ 3907,\ 4000,\ 4088,\ 4170,\ 4248,\ 4322 .
\]
For the corresponding integer $a$ we have $j^{1000}\le2^a$.
Substituting $a/1000$ for $\log j$ in \eqref{eq:eleven} leaves
a margin greater than $0.02$ in each case.
Using $2a_\ell\le\pi/2<11/7$ in \eqref{eq:trace} and
$\ell W_\ell/w\le0.355$, the total contribution at each $j$ to
the sum in \eqref{eq:joint} is less than
$4^j j^\ell 2^{-\ell\log j-2j-4}=1/16$. The eleven values of $j$
cannot give a sum of at least one.

Finally use Lemma~\ref{lem:shorten}. For the stated choice of
$\ell$ we have $\ell\le d$ and
$\ell W_\ell/w\le(3/25)\sqrt{4\pi\ln2}<0.355$.
Taking the leading term in $\sqrt\ell/10$ yields the last assertion.
\end{proof}

\section{Formalization and external dependencies}\label{app:formal}

The ancillary files contain Lean 4 proofs of the two consequences
of \eqref{eq:range} in Theorem~\ref{thm:ranges} and of the finite
$1/100$ bound in Theorem~\ref{thm:all}, subject to the explicit
premise below. The proofs of the leading coefficient $1/2$ and
the asymptotic coefficient $c_*$ in Section~\ref{sec:sharp}
have not been formalized.

\subsection{The external premise}

The circuit theorems in Lean take \code{NW.PrimeSupply}
as an explicit premise. For every prime $p$ it asserts the existence
of spectral flats over $\F_p$ in arbitrarily large finite dimensions.
OpenAI proved this result in Lean as
\hiersrc{PrimeFlats}{15-L16}{OAI.Hierarchy.prime_flats}~\cite{Lean}.
Its conclusion is
\hiersrc{MatrixBound}{20-L22}{UnboundedPrimeFieldFlats}, defined using
\hiersrc{FlatPrices}{13-L14}{HasSpectralFlat}. With these two definitions
extracted from the pinned sources, Lean verified by reflexivity
(\code{rfl}) that the propositions are definitionally equal.
The local check did not rebuild the upstream existence proof or
compile \code{NW/AllFields.lean}, the final import that discharges
the premise.

For fixed dimension the parameter \code{NW.PrimeGeometry} asks for
the corresponding system over every prime field in that dimension.
The proof of \code{NW.prime_in_dimension} takes the prime first
and restricts the dimension by isometric inclusion. The reduction
in Lemma~\ref{lem:descent} is what permits the computation field
to be arbitrary.

The proof of Theorem~\ref{thm:finite-prices} describes the calibration
using the diagonal laws in~\cite{Lean}. In the simplex argument
the code uses a finite set of sites. To implement the average
in \eqref{eq:compensate}, the list consisting of $x$ and $k$
copies of each $b^a$ is padded with copies of $b$ to a power
of two. All required midpoints are included before choosing
the spectral point. The displaced centroid has smallest coordinate
on $I$ equal to $(k+1-r)/(kr)\ge0$, so all added sites stay
in the simplex. Synchronized midpoints follow from
\booksrc{SiteTensor/Joint}{97-L125}{rawLogPrice_coupled_relocation}
by using one common fair bit at all indices. The padding terms
cancel. The finite average is \code{NW.finite_compensate}.
In the encoded comparisons in the text we use the compatible
prices on the whole flat. The group code equality of
Theorem~\ref{thm:group} is an external mathematical input to
Section~\ref{sec:encoding}.

\subsection{Statements and scope}

\begin{table}[htbp]
\centering\small
\renewcommand{\arraystretch}{1.25}
\caption{Principal Lean declarations. The circuit statements use the
prime-field premise described above.}\label{tab:formal}
\begin{tabular}{@{}p{.40\linewidth}p{.56\linewidth}@{}}
\toprule
Declaration & Statement or boundary of the proof\\
\midrule
\code{NWCells.finite} &
Proposition~\ref{prop:many} with $a_d\le\pi/4$ and
$W_d\le\sqrt{4\pi\ln d}$, for weighted tables.\\
\code{NWCells.bounded} &
The uniform bound for each fixed $A$ in
Theorem~\ref{thm:ranges}, for the projected NW closure.\\
\code{NWCells.expansion} &
The superpolynomial conclusion for the projected NW closure,
quantified over every fixed positive exponent.\\
\code{NWShort.improved_design}\newline
\code{NWFull.improved_design} &
The finite assertion of Theorem~\ref{thm:all} for exact computation
and the full closure, respectively.\\
\code{NWShort.improved_words}\newline
\code{NWFull.improved_words} &
Weighted versions with the fixed-dimensional premise and
$2\le w$.\\
\code{NWSplit.support_step}\newline
\code{NWSplit.beta_support} &
A disjunction for the finite bound of Proposition~\ref{prop:split}
and its asymptotic specialization, respectively. The second
alternative is a violation of \eqref{eq:score}.\\
\bottomrule
\end{tabular}
\end{table}

\paragraph{Many parts and shortening.}
The proof starts with the original directed acyclic circuit definition
\code{NW.Computable}. The statements \code{NWCells.circuit_cells}
and \code{NWCells.circuit_cover} construct the local tables and
collect terms as in Lemma~\ref{lem:cells}. A common list of sites
has one site for each possible set $U$, with unused sites placed
at the center. The center reads the entire list of indices, whereas
each leaf reads a single component. The bound
\code{NWNet.star_price} charges the size of the actual image of
that component. The proof \code{NWNet.compare} passes to the
power and centroid limits. The weighted finite consequences are
\code{NWCells.large} and \code{NWCells.fixed_ratio}. The last
absorption of a logarithm in \eqref{eq:range} is given in the text.

The definition \code{NWFull.FullBorder} uses a finite set of
monomials containing the entire support of the target and of
each output used to define the closure. The statement
\code{NWFull.FullBorder.image} proves the required implication for
affine substitutions followed by projection. Shortening in Lean
uses the projection property of the remaining words. The explicit
permutation of evaluation labels in Lemma~\ref{lem:shorten} is a
paper argument.

\paragraph{The entropy step.}
For the split bound, the code includes the common gate expansion,
the prime-field transfer after relabeling, the price upper bound,
the count of collisions for a random permutation of the binary cube,
the choice of one injection per block for all powers, and the
Gaussian estimates for the specified positions. For
\eqref{eq:ideal}, it proves the needed upper bound on the mass and
lower bound on the weighted sum. In particular, if $j'$ is opposite
$j$, the prefixes meeting $\{j,j'\}$ account for all thresholds
between $-M$ and $|u_j|$. A prefix $S$ meets at most $2a(S)$ ordered
pairs. Summing these interval bounds and integrating gives the
lower direction of the second identity.

The exact conclusion of \code{NWSplit.beta_support} for each fixed
$\epsilon>0$ in the range of Theorem~\ref{thm:main} is eventually
\[
         q^{(1/(2\sqrt2)-\epsilon)\sqrt d}\le s
         \quad\text{or}\quad
         \text{\code{NWSplit.supportAt} holds}.
\]
The second alternative asserts the existence, at the prescribed
positions, of a prime, an ordinary system of prices and a finite
injectively indexed support with nonzero weights violating
\eqref{eq:score}. The definitions \code{NWSplit.SupportViolation}
and \code{NWSplit.supportScore} specify that assertion without
reference to circuits. Its exclusion by Theorem~\ref{thm:entropy}
and Corollary~\ref{cor:score} is a mathematical proof in this paper.
The general copying and decoding argument has not been formalized.
The disjunction does not take the missing inequality as a hypothesis.

\paragraph{Other statements.}
The declaration \code{NW.main_from_primes} proves the specialization
of \eqref{eq:error} with leading coefficient
$\sqrt2(1-\tau)/3$. In Corollary~\ref{cor:abp} the formal arguments
start from the affine vertex recurrence or the middle products.
The graph interpretation, the count of middle vertices and the
$d!$ consequence are given in the text. For
Proposition~\ref{prop:control} the formal proof gives simultaneous
minors for $|U|\le r$. The program size bound is
established in Section~\ref{sec:rank} and has not been formalized.
The declaration \code{NWCancel.circuit_spread} bounds total support
and the union before deletion of the code in the circuit setting.
The general statement and its interpretation as cancellation are
proved in Section~\ref{sec:cancel}. The finite tree comparison in
Appendix~\ref{app:tree} has not been formalized.

\subsection{Ancillary files}

The directory \code{anc/lean/} contains the base project, including
the selected upstream sources. The default bundled records cover
$251$ upstream modules and $71$ local files. The directory
\code{anc/extension/} contains the additional Lean sources,
scripts and records. Its entry point \code{NewProof/Summary.lean}
prints the principal types and axiom reports. The records cover
$57$ modules compiled with Lean 4.34.1 and replayed with
\code{leanchecker}. The two sets of queries report only
\code{propext}, \code{Classical.choice} and \code{Quot.sound}.
Explicit premises appear in the types and are distinct from the
axioms reported by Lean. The ancillary guide gives the pinned
dependencies and the correspondence between statements and files.
Finite examples in the ancillary files are separate from the proofs.

\phantomsection
\section*{Author Contributions and Use of AI Tools}
\addcontentsline{toc}{section}{Author Contributions and Use of AI Tools}

Zetong Zhu posed the question of how much the cost of representing
a function can decrease when different terms use different
partitions of the variables. Zhu directed the work toward algebraic
complexity, proposed sums of ordered set-multilinear branching
programs as a starting point, suggested the synchronized midpoint
construction, and guided the mathematical development and the
Lean formalization. Jiankang Ren supervised the research and
provided feedback on the manuscript.

Zetong Zhu used OpenAI's GPT-6.3 Astra and Codex extensively in
this work. Their use included exploring proof strategies, developing
mathematical arguments and examples, writing Lean proofs and
supporting scripts, and drafting, translating and revising the
manuscript. Codex also assisted in organizing the ancillary
materials. Appendix~\ref{app:formal} specifies which results have
machine-checked proofs and which rely on the mathematical arguments
in the text. Zhu takes full responsibility for the contents of
this work.

\phantomsection\pdfbookmark[1]{References}{references}

\end{document}